\documentclass[twocolumn,aps,superscriptaddress,floatfix,nofootinbib]{revtex4-2}
\usepackage[T1]{fontenc}
\usepackage[utf8]{inputenc}
\usepackage{color}
\usepackage{bm}
\usepackage{amsmath}
\usepackage{amssymb}
\usepackage{graphicx}
\usepackage[bookmarks=false,
 breaklinks=false,pdfborder={0 0 1},backref=false,colorlinks=false]
 {hyperref}

\makeatletter

\providecommand{\tabularnewline}{\\}

\usepackage{placeins}
\usepackage{dblfloatfix}
\usepackage{bm}
\usepackage{xcolor}

\makeatother

\begin{document}
\title{Shape- and size-dependent precession and nutation dynamics in isolated
and dipolar-coupled nanomagnets}
\author{Roland Bastardis and Hamid Kachkachi}
\affiliation{Laboratoire PROMES CNRS (UPR-8521) \& Université de Perpignan Via
Domitia, Rambla de la thermodynamique, Tecnosud, 66100 Perpignan,
France}
\begin{abstract}
Nutation, a higher-frequency oscillation mode, has recently been detected
experimentally in continuous ferromagnetic thin films, but its microscopic
origin remains debated among several candidate mechanisms. In previous
works, we showed that spin misalignment induced by surface anisotropy
in finite-size nanomagnets with broken exchange bonds is one such
mechanism, producing nutation without invoking any phenomenological
inertial term. Here, we compare an atomistic multi-spin (MSP) description
with its macrospin (EOSP) reduction and obtain closed-form precession
and nutation frequencies for isolated prolate and oblate parallelepipeds,
and a numerically validated closed-form approximation for cylinders,
as functions of shape and applied-field direction. Then, extending
the analysis to a dipolar-coupled dimer, we obtain the symmetric-
and antisymmetric-mode frequencies for the normal, parallel, and mixed
configurations, and show that the parallel configuration, with the
field and easy axis both along the dimer bond, gives the highest and
most easily resolved nutation frequency, making it the configuration
of choice for experiments. We further show that the point-dipole approximation
is insufficient once nanomagnets are packed closely enough for realistic
assemblies, and that the resulting shape correction to the dipolar
coupling must be retained. All analytical results are validated against
direct numerical integration of the atomistic and macrospin equations
of motion. 
\end{abstract}
\maketitle

\section{Introduction}

\label{sec:intro}

The magnetization dynamics of nanoscale ferromagnets is conventionally
described by the Landau-Lifshitz-Gilbert (LLG) equation, in which
the magnetization precesses about the effective field and relaxes
toward it at a rate set by the damping constant. Extending this description
to short time scales requires an additional inertial term, first introduced
phenomenologically by Ciornei \emph{et al.}~\cite{Ciornei_PhysRevB2011}
and further developed in Refs.~\cite{Olive_JAP_2012,Bhattacharjee_PhysRevLett2012}:
on top of the usual precession, this term predicts a higher-frequency
oscillatory mode commonly referred to as \emph{nutation}. Whether
this mode should be regarded as a genuine, microscopically-grounded
feature of the magnetization dynamics, or as a phenomenological addition
to the LLG equation, remains under active discussion~\cite{Fahnle_PhysRevB2011,Bhattacharjee_PhysRevLett2012,LiEtAl_prb15,MondalEtal_PhysRevB2017,ThiNico_epjb21}.

Experimentally, nutation has so far been resolved almost exclusively
in thin ferromagnetic films driven by intense terahertz or optical
excitation. Neeraj \emph{et al.}~\cite{NeerajEtAl_nat21} reported
its first clear observation, at a frequency near $0.5\,\mathrm{THz}$,
in a permalloy (Ni$_{80}$Fe$_{20}$) film following single-cycle
THz-pulse excitation; Unikandanunni \emph{et al.}~\cite{Unikandanunni_prl22}
subsequently resolved nutation in epitaxial cobalt films across several
crystalline phases, and De \emph{et al.}~\cite{DeEtAl_arxiv24} used
optical-pulse excitation to demonstrate a transient decoupling of
the magnetization from its angular momentum, again in a permalloy
film. In each case, however, the nutation mode was resolved in a continuous,
unpatterned film. To our knowledge, nutation has not yet been measured in
an assembly of nanomagnets. These measurements nonetheless call for
quantitative, geometry- and material-specific predictions of the nutation
frequency against which they can be directly compared; the present
work aims to contribute to such predictions, for isolated nanomagnets
and, in anticipation of the assembly case, for the dipolar-coupled
dimer.

In earlier work~\cite{bastardis18prb,AdamsEtAl_prb24_110,KacThi_prb2026}
we showed that surface effects in finite-size nanomagnets may excite
nutation modes in the macroscopic magnetization dynamics, without
any \textit{ad hoc} inertial term: nutation then emerges as a natural
consequence of the coupling between core and surface spins. Building
on this observation, we ask here how the resulting precession and
nutation frequencies depend on the size and shape of the nanomagnet.
We consider two families of structures with square cross section,
prolate and oblate, together with cylindrical
oblate structures, all built on a simple-cubic lattice. For an isolated
nanomagnet, we compare an atomistic multi-spin (MSP) description with
an effective one-spin (macrospin, EOSP) description, for which we
obtain closed-form expressions for the precession and nutation frequencies.
We then extend the macrospin framework to a dipolar-coupled dimer,
following the formalism of Franco \emph{et al.}~\cite{francoetal14jap},
and examine how the dipolar interaction shifts the precession frequency
and generates its own nutation modes. This extension is important
in more realistic systems of interacting assemblies of nanomagnets,
of which the dimer is a building block.

The paper is organized as follows. Section~\ref{sec:models} introduces
the MSP and EOSP models. Section~\ref{sec:prolate} treats the prolate
parallelepiped analytically, for a DC field applied along the easy
axis and along a hard axis. Section~\ref{sec:oblate} extends the
macrospin treatment to the oblate parallelepiped, including the general
(off-symmetry-axis) form of the precession frequency. Section~\ref{sec:cylinder}
discusses the cylindrical oblate structure, for which the shape-induced
surface anisotropy is only partially resolved analytically. Section~\ref{sec:dimers}
treats two dipolar-coupled nanomagnets. Section~\ref{sec:conclusion}
concludes and lists open points for future work.

\section{Models}

\begin{figure}[t]
\includegraphics[width=1\columnwidth]{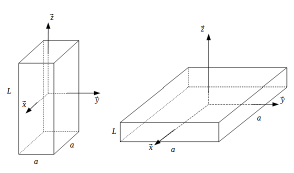} \caption{Structures considered in this work: prolate parallelepiped (left)
and oblate parallelepiped (right), both with square cross section
and built on a simple-cubic lattice.}
\label{fig:shapes}
\end{figure}

\label{sec:models}

We consider two complementary descriptions of the magnetization dynamics
of a single-domain nanomagnet: an atomistic, multi-spin (MSP) model,
in which the dynamics of every individual atomic magnetic moment is followed
explicitly, and a macrospin (effective one-spin, EOSP) model, in which
the nanomagnet is described by a single net magnetic moment $\mathbf{m}$,
evolving in an effective energy potential\cite{garkac03prl,kachkachi07j3m,yanesetal07prb,AdamsEtal_ps23,AdamsEtAl_prb24_110,lopezvazquezetal26prb}.
The dynamics of both models is governed by the Landau-Lifshitz (LL)
equation.

\subsection{Atomistic (multi-spin) model}

\label{sec:MSP}

The dynamics of a classical spin model of a nanomagnet made of $\mathcal{N}$
spins $\mathbf{s}_{i}$ ($|\mathbf{s}_{i}|=1$) arranged on a simple-cubic
lattice is described by the Landau-Lifshitz equation 
\begin{equation}
\frac{d\mathbf{s}_{i}}{d\tau}=-\mathbf{s}_{i}\times\bm{h}_{\mathrm{eff},i}-\alpha\,\mathbf{s}_{i}\times\big(\mathbf{s}_{i}\times\bm{h}_{\mathrm{eff},i}\big),\label{eq:LLE_MSP}
\end{equation}
where $\tau=\gamma Jt/\mu_{a}$ is the reduced (dimensionless) time,
$\alpha$ the dimensionless damping constant, and $\bm{h}_{\mathrm{eff},i}$
the dimensionless effective field acting on spin $i$, 
\begin{align}
\bm{h}_{\mathrm{eff},i}= & \,h\,\bm{e}_{h}+\sum_{j}^{z_{i}}\bm{s}_{j}+2k_{c}\,s_{i}^{z}\,\bm{e}_{z}-k_{s}\sum_{j}^{z_{i}}\big(\bm{s}_{i}\cdot\bm{e}_{ij}\big)\bm{e}_{ij}\nonumber \\
 & -\sum_{\alpha=x,y,z}\eta_{\alpha}\,m_{\alpha}\,\bm{e}_{\alpha}.\label{eq:heff_MSP}
\end{align}

The first term is an external DC Zeeman field of reduced amplitude
$h\equiv\mu_{a}(\mu_{0}H_{\mathrm{dc}})/J$, applied along
a fixed direction $\bm{e}_{h}$ and identical for every spin carrying
an atomic magnetic moment $\mu_{a}$. The second term is the reduced
nearest-neighbor exchange field with the (ferromagnetic) exchange
coupling $J$. The third and fourth terms are the core and surface
anisotropy contributions, with reduced constants $k_{c}\equiv K_{c}/J$
(uniaxial, along $z$, core spins) and $k_{s}\equiv K_{s}/J$ (Néel-type,
surface spins), $\bm{e}_{ij}$ the unit vector joining nearest-neighbor
spins $i,j$, and $z_{i}$ the coordination number at site $i$. The
last term is the demagnetizing field, written in terms of the components,
$m_{\alpha},\alpha=x,y,z$, of the net magnetic moment $\mathbf{m}=\mathcal{N}^{-1}\sum_{i}^{\mathcal{N}}\bm{s}_{i}$
and of the shape-dependent demagnetizing factors $\eta_{x,y,z}$.
For a rectangular box [see Fig.~\ref{fig:shapes}] of square cross section $a\times a$ (along
$\bm{e}_{x,y}$) and length $L$ (along $\bm{e}_{z}$), approximating
the cross section by a disk of equal area ($a^{2}\simeq\pi R^{2}$),
the demagnetizing factors take the closed form~\cite{Wysin},
\begin{align}
\eta_{x}=\eta_{y} & \simeq\frac{\mu_{a}(\mu_{0}M_{s})}{J}\left[\frac{1}{2}\Big(1+\frac{a^{2}}{\pi L^{2}}\Big)^{1/2}-\frac{a}{2L\sqrt{\pi}}\right],\nonumber \\
\eta_{z} & \simeq\frac{\mu_{a}(\mu_{0}M_{s})}{J}\left[1+\frac{a}{L\sqrt{\pi}}-\Big(1+\frac{a^{2}}{\pi L^{2}}\Big)^{1/2}\right],\label{eq:demag}
\end{align}
where $M_{s}$ is the saturation magnetization of the underlying material.

For the prolate and oblate geometries treated below, the square cross
section gives $N_{x}=N_{y}$ for the side lengths and $\eta_{x}=\eta_{y}$
for the demagnetizing factors; we write $N_{x}=N_{y}\equiv N_{\perp}$
and $\eta_{x}=\eta_{y}\equiv\eta_{\perp}$.

Orders of magnitude. For cobalt\cite{jametetal01prl,jametetal04prb},
for instance, we have: Bohr magneton $\mu_{B}=9.274\times10^{-24}\,\mathrm{J/T}$,
atomic magnetic moment $\mu_{a}=n_{0}\mu_{B}$ with $n_{0}\simeq1.7$,
exchange coupling $J=8\,\mathrm{meV}$, giving a reduced time unit
$\tau_{s}=70\,\mathrm{fs}$ and $\mu_{0}\mu_{a}M_{s}/J\simeq0.022$.

Eq.~\eqref{eq:LLE_MSP} is integrated with a fourth-order Runge-Kutta
scheme. For each geometry the spins are first relaxed to equilibrium
from a random configuration using a large damping ($\alpha\sim1$),
then tilted by a fixed angle from equilibrium; the damping
is reset and the net moment $\mathbf{m}(t)$ recorded. Then, the last
term in Eq. (\ref{eq:heff_MSP}) is computed and added to the effective
field, and the whole procedure is repeated till convergence.

\subsection{Macrospin (EOSP) model}

\label{sec:EOSP}

The effective one-spin dynamics obeys 
\begin{equation}
\frac{d\mathbf{m}}{d\tau}=-\mathbf{m}\times\mathbf{b},\label{eq:LLE_EOSP}
\end{equation}
with an effective field $\mathbf{b}=(b_{x},b_{y},b_{z})$ combining
a DC field $h\bm{e}_{h}$, with Cartesian components $h_{\alpha}\equiv h\,(\bm{e}_{h}\cdot\bm{e}_{\alpha})$,
uniaxial anisotropy, surface anisotropy, the demagnetizing field,
and a shape-induced fourth-order (cubic) anisotropy of constant $k_{4}$:
\begin{align}
b_{\alpha} & =h_{\alpha}+2k_{2}\delta_{\alpha,z}\,m_{\alpha}+\Big(\frac{2k_{s}}{N_{\alpha}}-\eta_{\alpha}\Big)m_{\alpha}\nonumber \\
 & \quad-4k_{4}m_{\alpha}^{3},\qquad\alpha=x,y,z.\label{eq:b_EOSP}
\end{align}

Here $\delta_{\alpha,z}=1$ if the uniaxial easy axis lies along $\bm{e}_{\alpha}$
and $0$ otherwise. The constants $k_{2}$ and $k_{4}$ in Eq.~\eqref{eq:b_EOSP}
are not independent phenomenological parameters: both originate microscopically
from the core anisotropy and surface (Néel) anisotropy $k_{s}$ of
Eq.~\eqref{eq:heff_MSP}, once the non-collinear relaxation of the
surface spins away from the macrospin direction is taken into account.
Garanin and Kachkachi~\cite{garkac03prl} showed, for a nearly spherical
nanomagnet, that expanding this relaxation to second order generates
an effective fourth-order (cubic-symmetry) contribution to the macrospin
energy proportional to $k_{s}^{2}$: this is the microscopic origin
of $k_{4}$, empirically matched against the MSP dynamics in Sec.~\ref{sec:oblate}.
Garanin~\cite{Garanin_PhysRevB.98.054427} extended the calculation
to the rectangular-box geometry used here, providing both the exact
first-order (rigid-spin) renormalization $2k_{s}N_{j}N_{k}/\mathcal{N}$
of the linear terms in Eq.~\eqref{eq:b_EOSP} (Sec.~\ref{sec:cylinder})
and, at second order, the same $k_{s}^{2}$-type quartic contribution.
By contrast, $k_{2}$ is the core (volume) uniaxial anisotropy constant
$k_{c}$ of Eq.~\eqref{eq:heff_MSP}, renormalized by the fraction
of fully-coordinated core spins, as was shown in Ref. \cite{Kachkachi_PhysRevB2006}:
for the parameters of Sec.~\ref{sec:dimer_k4} ($k_{2}=0.000665$,
$k_{c}=0.001$, $N_{c}=2639$, $\mathcal{N}=3969$), $k_{2}/k_{c}=0.665$
matches $N_{c}/\mathcal{N}=0.6649$ to within numerical precision,
which is consistent with $k_{2}\equiv(N_{c}/\mathcal{N})k_{c}$. This
result also mirrors that of Ref. \cite{Garanin_PhysRevB.98.054427},
where the analogous core-anisotropy contribution to the effective
field is $2k_{2}m_{z}\bm{e}_{z}$.

\section{Isolated nanomagnet: prolate parallelepiped}
\label{sec:prolate}

We consider a prolate structure with square cross section $a\times a$
in the $xy$ plane and a longer side $L$ along $z$ (left panel of
Fig.~\ref{fig:shapes}), with core anisotropy $k_{c}>0$ and surface
anisotropy $k_{s}>0$ favoring alignment along $z$. With $N_{x}=N_{y}\equiv N_{\perp}$
and $\eta_{x}=\eta_{y}\equiv\eta_{\perp}$, we define the shape-renormalized
anisotropy constants 
\begin{equation}
B_{\perp}\equiv\frac{2k_{s}}{N_{\perp}}-\eta_{\perp},\qquad B_{z}\equiv2k_{2}+\frac{2k_{s}}{N_{z}}-\eta_{z},\label{eq:B_prolate_def}
\end{equation}
which combine the surface-anisotropy and demagnetizing contributions
and enter the precession frequency derived in Sec.~\ref{sec:prolate_z}
below; their numerical value (but not their functional form) depends
on the aspect ratio of the nanomagnet. We begin in Sec.~\ref{sec:prolate_nofield}
with the zero-field MSP dynamics, which already reveals how the nanomagnet's
shape sets its own precession and nutation frequencies through $B_{\perp},B_{z}$;
we then solve Eq.~\eqref{eq:LLE_EOSP} analytically for a DC field
applied along $z$ (Sec.~\ref{sec:prolate_z}) and along $x$ (Sec.~\ref{sec:prolate_x}),
and compare the resulting frequencies with the MSP results.

For the prolate parallelepiped, the demagnetizing field favours the
long axis $z$, while the surface anisotropy favours the short transverse
axes $x$ and $y$. For the parameters used here ($k_{c}=0.001$,
$k_{s}=0.01$), the demagnetizing contribution dominates, so the easy
axis lies along $z$; the dynamics discussed below is obtained by
tilting the magnetization away from this equilibrium, to initial angles
($\theta_{0}, \varphi_{0}$), and following its relaxation-free
precession and nutation under Eq.~\eqref{eq:LLE_EOSP}.

\subsection{Without DC field}
\label{sec:prolate_nofield}

\begin{figure}[h!]
\centering \includegraphics[width=1\columnwidth]{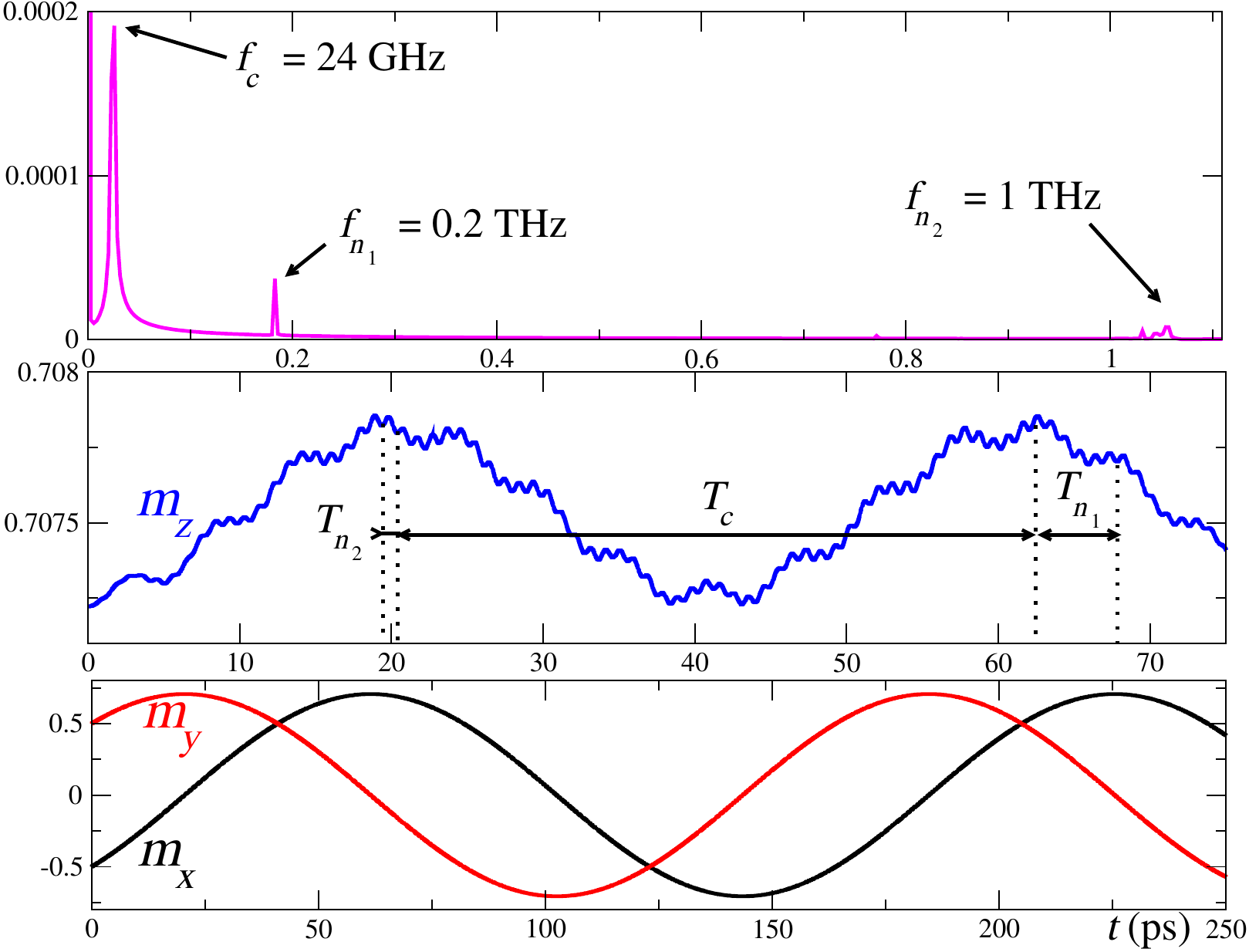} \caption{MSP dynamics of the $9\times9\times21$ prolate structure. Top: discrete
Fourier transform of $m_{z}(t)$, showing the nutation frequency
$f_c = 4\times f_{p}\simeq24\,\mathrm{GHz}$ and the two higher-frequency nutation
modes $f_{n_{1}}\simeq0.2\,\mathrm{THz}$, $f_{n_{2}}\simeq1\,\mathrm{THz}$.
Bottom: corresponding time profile of the reduced moment $m_{\alpha}(t)$,
with the periods $T_{c},T_{n_{1}},T_{n_{2}}$ associated with these
three frequencies indicated.}
\label{fig:Prolate9921}
\end{figure}
\begin{figure}[h!]
\centering \includegraphics[width=1\columnwidth]{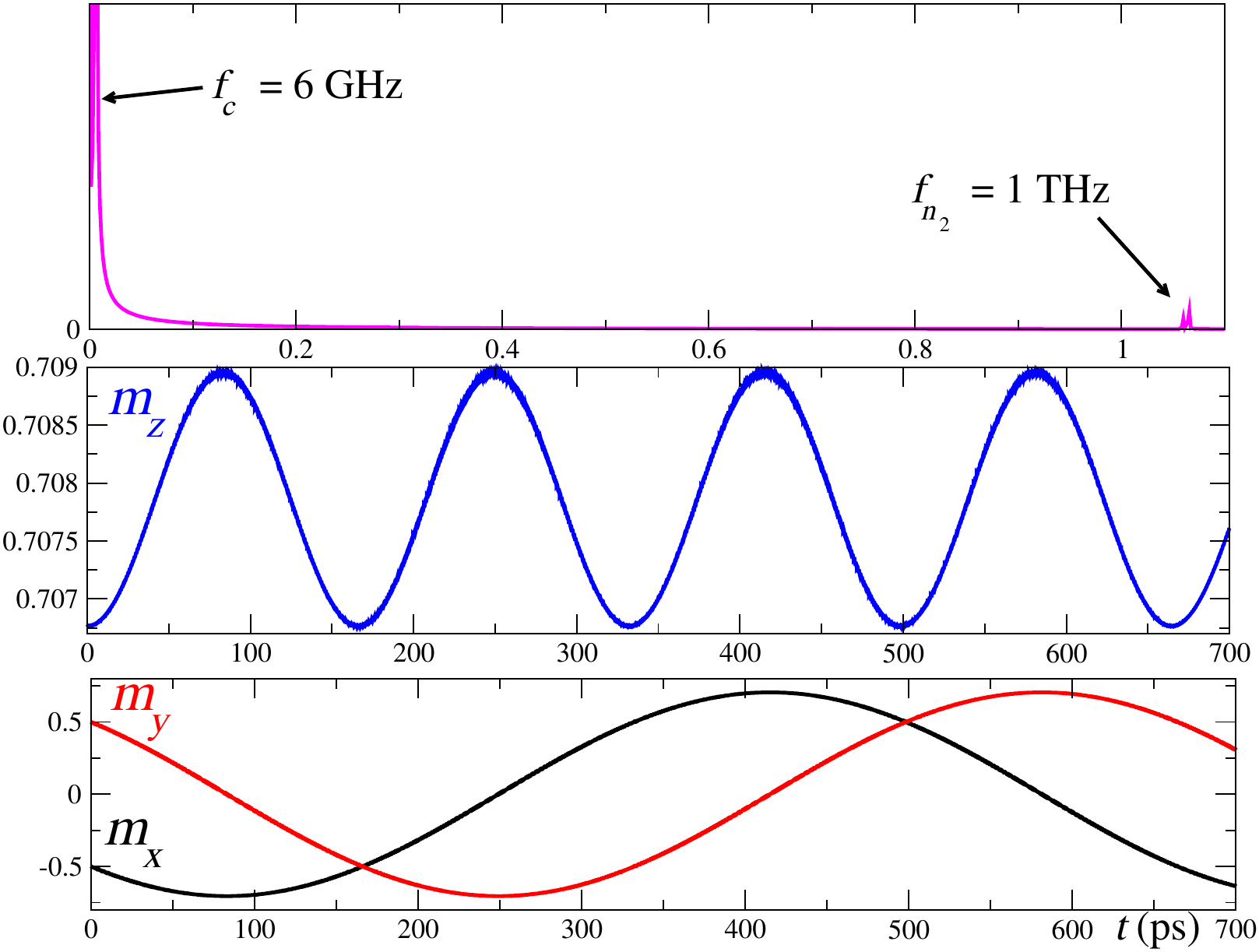} \caption{MSP time evolution of the net magnetization for a cubic structure
($9\times9\times9$) with the same anisotropy values as Fig.~\ref{fig:Prolate9921}:
the $m_{z}$ discrete Fourier transform shows only $f_c = 4\times f_{p}= 6\,\mathrm{GHz}$
and $f_{n_{2}}=1\,\mathrm{THz}$, without the prolate structure's
$f_{n_{1}}$.}
\label{fig:Cubic999}
\end{figure}

Before deriving the analytical frequencies, we isolate the nanomagnet's
shape dependence, through $B_{\perp},B_{z}$, from the underlying
cubic-lattice symmetry by comparing the zero-field ($h=0$) MSP dynamics
of a $9\times9\times21$ prolate structure ($k_{c}=0.001$, $k_{s}=0.01$)
with a $9\times9\times9$ cube of the same anisotropy, already discussed
in Refs.~\cite{bastardis18prb,AdamsEtAl_prb24_110}: tilting the
magnetization away from equilibrium and letting it precess freely,
with no DC field applied. 

Plots in Figs. \ref{fig:Prolate9921} and \ref{fig:Cubic999} show
a nutation frequency at exactly four times the precession frequency,
$f_{c}=4f_{p}$ (Figs.~\ref{fig:Prolate9921}-\ref{fig:Cubic999}):
a signature of the cubic-lattice symmetry common to both, which only
sets the overall scale of $f_{p}$ (and hence $f_{c}$) through $B_{\perp},B_{z}$.
The prolate structure additionally shows a higher-frequency mode $f_{n_{1}}$
absent in the cube, together with a still higher mode $f_{n_{2}}$
present in both and attributed to atomic-scale spin fluctuations beyond
the macrospin description, discussed further in Sec.~\ref{sec:prolate_z}.

\subsection{DC field along $z$}

\label{sec:prolate_z}

We derive the precession and nutation frequencies analytically for
a DC field applied along the easy axis $z$, extending the treatment
of Ref.~\cite{AdamsEtAl_prb24_110}, obtained for an isolated cube-shaped
nanomagnet with core and surface-induced cubic anisotropy alone, by
adding the demagnetizing and Zeeman fields appropriate to the prolate
geometry. Because $\eta_{x}=\eta_{y}$ and $N_{x}=N_{y}$ for this
shape, the plane transverse to $z$ remains isotropic under the demagnetizing
and core/surface-anisotropy fields, exactly as for the cube of Ref.~\cite{AdamsEtAl_prb24_110}:
the two additional fields only renormalize the effective anisotropy
constants $B_{\perp},B_{z}$ of Eq.~\eqref{eq:B_prolate_def}, without
altering the functional form of $\omega_{p}$, which is fixed by the cubic-lattice symmetry common to both shapes.

Writing $\mathbf{m}=(\sin\theta\cos\phi,\sin\theta\sin\phi,\cos\theta)$
and projecting Eq.~\eqref{eq:b_EOSP} onto the spherical basis $(\bm{e}_{r},\bm{e}_{\theta},\bm{e}_{\phi})$
gives, after using $\cos^{4}\phi+\sin^{4}\phi=\tfrac{3}{4}+\tfrac{1}{4}\cos4\phi$,
\begin{align}
b_{\theta} & =\sin\theta\cos\theta\Big[B_{\perp}-B_{z}-3k_{4}\sin^{2}\theta+4k_{4}\cos^{2}\theta\nonumber \\
 & \hspace{2.7em}-k_{4}\sin^{2}\theta\cos4\phi\Big]-h\sin\theta,\nonumber \\
b_{\phi} & =k_{4}\sin^{3}\theta\sin4\phi.\label{eq:btheta_bphi}
\end{align}
The equations of motion $\dot{\theta}=b_{\phi}$, $\dot{\phi}=-b_{\theta}/\sin\theta$
are solved perturbatively to first order in $k_{4}$, setting $\theta\simeq\theta_{0}$
and $\phi(\tau)\simeq\phi_{0}+\omega_{p}\tau$ in the oscillating
terms. The zeroth-order (secular) equation for $\phi$ gives the precession
frequency 
\begin{equation}
\omega_{p}=h+\cos\theta_{0}\Big[B_{z}-B_{\perp}+\left(3-7\cos^{2}\theta_{0}\right)k_{4}\Big],\label{eq:omega_p_z}
\end{equation}
and integrating the first-order corrections yields 
\begin{subequations}
\begin{align}
\theta(\tau) & \simeq\theta_{0}+\frac{k_{4}}{4\omega_{p}}\sin^{3}\theta_{0}\Big[\cos4\phi_{0}-\cos(4\phi_{0}+4\omega_{p}\tau)\Big],\label{eq:theta_tau}\\
\phi(\tau) & \simeq\phi_{0}+\omega_{p}\tau+\frac{k_{4}}{4\omega_{p}}\sin^{2}\theta_{0}\cos\theta_{0}\nonumber \\
 & \quad\times\Big[\sin(4\phi_{0}+4\omega_{p}\tau)-\sin4\phi_{0}\Big].\label{eq:phi_tau}
\end{align}
\end{subequations}

Eq.~\eqref{eq:theta_tau}-\eqref{eq:phi_tau} show that, on top of the uniform precession
of $\phi$ at frequency $\omega_{p}$, the polar angle $\theta$ (and
hence $m_{z}=\cos\theta$) oscillates at frequency $\omega_{c}=4\omega_{p}$:
this is the cubic-anisotropy-induced nutation mode\cite{bastardis18prb, AdamsEtAl_prb24_110}.

This factor of $4$ is independent of the aspect ratio: it follows
entirely from the $\cos4\phi$ azimuthal structure of the quartic-anisotropy
$k_{4}$ term in Eq.~\eqref{eq:btheta_bphi}, itself a direct consequence
of $k_{4}(m_{x}^{3}\bm{e}_{x}+m_{y}^{3}\bm{e}_{y}+m_{z}^{3}\bm{e}_{z})$,
\textit{i.e.}, a cubic-symmetry form of the effective field (Sec.~\ref{sec:models});
this is the same mechanism, and the same $\omega_{c}=4\omega_{p}$
ratio, as for the cubic structure of Fig.~\ref{fig:Cubic999}. Only
the numerical value of $\omega_{p}$ itself, set by the shape-dependent
$B_{\perp},B_{z}$ through Eq.~\eqref{eq:omega_p_z}, changes with
the aspect ratio; the shape of the nanomagnet therefore selects the
nutation frequency without altering its order.

\begin{figure}[t]
\centering \includegraphics[width=1\columnwidth]{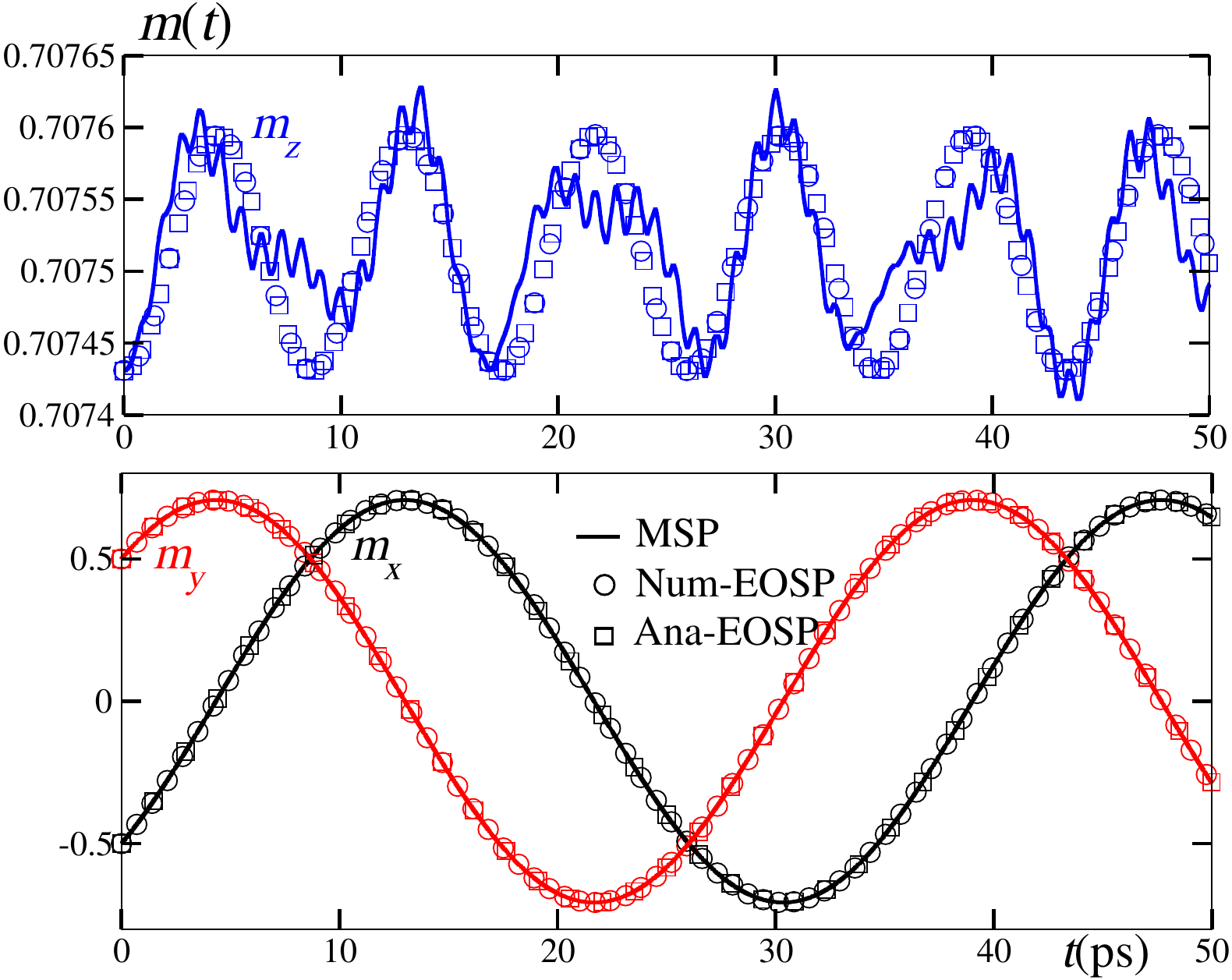} \caption{Numerical MSP (continued lines), numerical EOSP (circles), and analytical
EOSP (squares), from Eqs.~\eqref{eq:omega_p_z}-\eqref{eq:phi_tau},
time profiles $m_{x}(t)$, $m_{y}(t)$, $m_{z}(t)$ for the prolate
structure with $h=0.01$. The precession of $m_{x},m_{y}$ at $\omega_{p}$
and the superimposed cubic-anisotropy nutation of $m_{z}$ at $\omega_{c}=4\omega_{p}$
are well reproduced by EOSP and the analytical results, while the
additional atomic-scale fluctuation terms visible in the MSP curves
(as in Fig.~\ref{fig:Cubic999}) are not captured by EOSP.}
\label{fig:M_time_2} 
\end{figure}

Equations~\eqref{eq:theta_tau}-\eqref{eq:phi_tau} for the perturbative
time dependence of $\theta(\tau)$ and $\phi(\tau)$ are confirmed
independently in Fig.~\ref{fig:M_time_2}, for another set of parameters
($h=0.01$). The figure shows the MSP time profiles (continued lines)
for $m_{x}(t)$, $m_{y}(t)$, $m_{z}(t)$ together with the corresponding
numerical EOSP (circles) and analytical EOSP, Eqs.~\eqref{eq:omega_p_z}-\eqref{eq:phi_tau}
predictions (squares). The fourth-order anisotropy constant is $k_{4}=\varepsilon\,k_{s}^{2}/z$,
with $\varepsilon=1$ obtained by fitting the amplitude of $m_{z}$
in the EOSP simulation to the MSP value. The numerical EOSP and its
analytical curves accurately reproduce the periods associated with
the precession frequency $\omega_{p}$ and the cubic-anisotropy nutation
frequency $\omega_{c}=4\omega_{p}$; unlike the MSP curves, however,
they do not reproduce the additional high-frequency fluctuation terms
($\omega_{n_{1}}$, $\omega_{n_{2}}$) that the atomistic MSP dynamics
still carries in the presence of the DC field; these are the same
atomic-scale spin-fluctuation modes already noted for the perfect
cube in Fig.~\ref{fig:Cubic999}. These fluctuation terms lie beyond
the macrospin description: the EOSP model and the analytical solution
of Eqs.~\eqref{eq:omega_p_z}-\eqref{eq:phi_tau} retain only the $\omega_{p}$ and $\omega_{c}$ modes.

\subsection{DC field along $x$}

\label{sec:prolate_x}

Unlike the case of a field along $z$ discussed above, where the equilibrium
direction coincides with an axis shared by the applied field and by
the cubic-lattice symmetry, applying the field along the hard axis
$x$ selects a different equilibrium, and the symmetry of the problem
changes with it: the plane transverse to the field is now $yz$ rather
than $xy$, and $\eta_{y}\ne\eta_{z}$ as well as $N_{y}\ne N_{z}$
make this plane intrinsically anisotropic, unlike the isotropic $xy$
plane dealt with in the previous section. Consequently, we adopt here
a different strategy which consists in linearizing the dynamics directly about the
(fixed-axis) equilibrium in Cartesian components rather than continuing
to work with the exact spherical equations of motion. This local-linearization
approach is the one we use throughout the remainder of the manuscript,
including the oblate parallelepiped and the cylindrical geometry of
Secs.~\ref{sec:oblate}-\ref{sec:cylinder}.

For a field applied along the hard axis $x$, the equilibrium magnetization
saturates along $x$. Then, writing $m_{x}\simeq1-\tfrac{1}{2}(m_{y}^{2}+m_{z}^{2})$
and linearizing Eq.~\eqref{eq:b_EOSP} in the small transverse components
$m_{y},m_{z}\ll1$ (keeping the cubic term along $x$, $m_{x}^{3}\simeq1$,
but dropping $m_{y}^{3},m_{z}^{3}$) gives 
\begin{equation}
b_{x}\simeq h+B_{\perp}-4k_{4},\qquad b_{y}\simeq B_{\perp}m_{y},\qquad b_{z}\simeq B_{z}m_{z}.
\end{equation}
The transverse components of Eq.~\eqref{eq:LLE_EOSP} then decouple
into a linear system, 
\begin{equation}
\dot{m}_{y}=-K_{z}m_{z},\qquad\dot{m}_{z}=K_{y}m_{y},
\end{equation}
with 
\begin{equation}
K_{y}=h-4k_{4},\qquad K_{z}=h-4k_{4}+B_{\perp}-B_{z},\label{eq:Ky_Kz_def}
\end{equation}
which is equivalent to a harmonic oscillator of frequency 
\begin{equation}
\omega_{p}=\sqrt{K_{y}K_{z}},\label{eq:omega0_x}
\end{equation}
with solutions 
\begin{align}
m_{y}(\tau) & =m_{y}(0)\cos(\omega_{p}\tau)-m_{z}(0)\sqrt{\tfrac{K_{z}}{K_{y}}}\sin(\omega_{p}\tau),\nonumber \\
m_{z}(\tau) & =m_{z}(0)\cos(\omega_{p}\tau)+m_{y}(0)\sqrt{\tfrac{K_{y}}{K_{z}}}\sin(\omega_{p}\tau).\label{eq:my_mz_x}
\end{align}

Since $K_{y}\ne K_{z}$ in general, the precession trajectory is elliptical
rather than circular, with $m_{x}(\tau)\simeq1-\tfrac{1}{2}[m_{y}(\tau)^{2}+m_{z}(\tau)^{2}]$
oscillating at $2\omega_{p}$.

To see explicitly how this frequency doubling arises, consider the
illustrative case of an initial tip purely along $y$, $m_{z}(0)=0$,
$m_{y}(0)=m_{0}$, for which Eq.~\eqref{eq:my_mz_x} reduces to $m_{y}(\tau)=m_{0}\cos(\omega_{p}\tau)$
and $m_{z}(\tau)=m_{0}\sqrt{K_{y}/K_{z}}\,\sin(\omega_{p}\tau)$,
so that 
\begin{equation}
m_{y}(\tau)^{2}+m_{z}(\tau)^{2}=m_{0}^{2}\Big[\tfrac{K_{y}}{K_{z}}+\big(1-\tfrac{K_{y}}{K_{z}}\big)\cos^{2}(\omega_{p}\tau)\Big].\label{eq:my2mz2_x}
\end{equation}
Then, using $\cos^{2}(\omega_{p}\tau)=\tfrac{1}{2}\big[1+\cos(2\omega_{p}\tau)\big]$ to linearize this squared amplitude, we obtain
\begin{align}
m_{x}(\tau) & \simeq1-\tfrac{1}{2}\big[m_{y}(\tau)^{2}+m_{z}(\tau)^{2}\big]\nonumber \\
 & =\mathrm{const}-\frac{m_{0}^{2}}{4}\Big(1-\frac{K_{y}}{K_{z}}\Big)\cos(2\omega_{p}\tau),\label{eq:mx_2omega0}
\end{align}
which shows that $m_{x}$ oscillates at exactly $2\omega_{p}$, with
an amplitude that vanishes when $K_{y}=K_{z}$ (circular precession,
for which $m_{y}^{2}+m_{z}^{2}$ is strictly constant). A general
initial condition follows the same pattern: squaring the linear combinations
of $\cos(\omega_{p}\tau)$ and $\sin(\omega_{p}\tau)$ in Eq.~\eqref{eq:my_mz_x}
always produces $\cos^{2}(\omega_{p}\tau)$, $\sin^{2}(\omega_{p}\tau)$,
and $\sin(\omega_{p}\tau)\cos(\omega_{p}\tau)$ terms, all of which
reduce, via the same double-angle identities, to a constant plus a
single term at $2\omega_{p}$; $m_{x}$ therefore never carries a
component at $\omega_{p}$ itself, only at $2\omega_{p}$ (and at
$0$).

Unlike the case $h\parallel z$ of Sec.~\ref{sec:prolate_z}, the
solution above gives $m_{x}$ a component at $2\omega_{p}$ but no
$4\omega_{p}$ mode. The four-fold structure responsible for $\omega_{c}=4\omega_{p}$
emerges from the cubic symmetry of the $k_{4}$ term, which is common
to the $x$, $y$, and $z$ axes; what differs between the two field
orientations is the hierarchy of the terms that break the symmetry
of the plane transverse to the field. For $h\parallel z$, the fact that $\eta_{x}=\eta_{y}$
and $N_{x}=N_{y}$ makes this plane isotropic at zeroth order, so that
$k_{4}$ is the only source of transverse anisotropy and directly
yields the nutation frequency $\omega_{c}=4\omega_{p}$ of Eq.~\eqref{eq:theta_tau}.
For $h\parallel x$, the transverse plane $yz$ is already anisotropic
through the shape-dependent splitting $K_{z}-K_{y}=B_{\perp}-B_{z}$,
Eq.~\eqref{eq:Ky_Kz_def}, which is of zeroth order in $k_{4}$. Since $m_{x}\simeq1-\tfrac{1}{2}(m_{y}^{2}+m_{z}^{2})$, this splitting
alone gives the $2\omega_{p}$ line of Eq.~\eqref{eq:mx_2omega0}.
The $k_{4}$ term is then pushed to higher order: it only enters through
the cubic terms dropped in the linearization of Eq.~\eqref{eq:my_mz_x},
and gives rise to additional, much weaker modes at higher frequency
(such as a $4\omega_{p}$ component) that lie beyond the order kept
here, rather than being forbidden by symmetry.

\begin{figure}[t]
\centering \includegraphics[width=1\columnwidth]{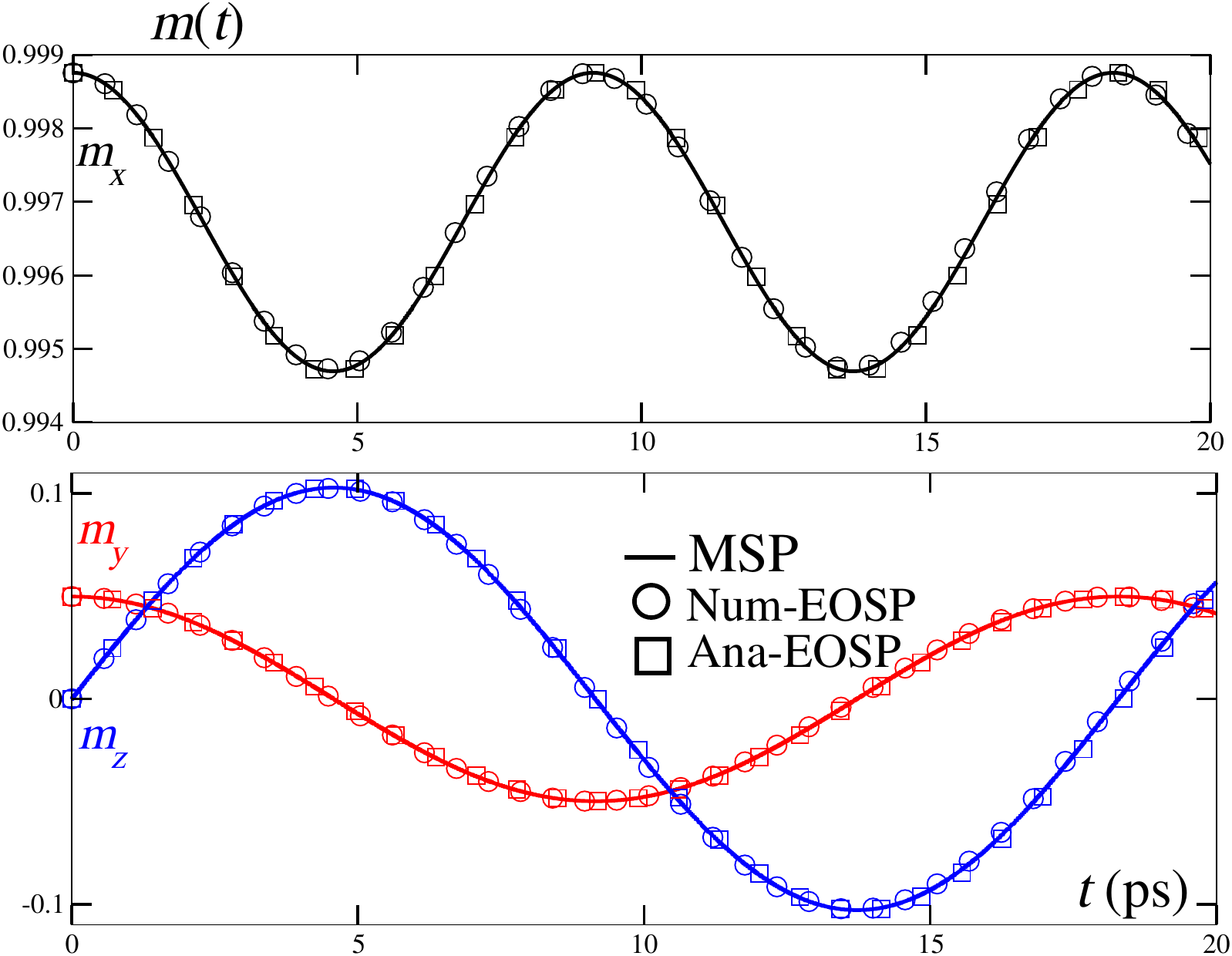} \caption{Numerical MSP (lines), numerical EOSP (circles), and analytical
EOSP (squares), Eq.~\eqref{eq:my_mz_x}, time profiles for the prolate
structure with the field along the hard axis $x$ ($h=0.005$), and
a small initial deviation $0.05$ from equilibrium, confirming Eq.~\eqref{eq:my_mz_x}
and the absence of resolvable atomic-scale fluctuations at this small
excitation amplitude.}
\label{fig:M_time_63} 
\end{figure}

Fig.~\ref{fig:M_time_63} shows the corresponding comparison for
the field-along-$x$ case: the MSP time profiles (lines) for $m_{x}(t)$,
$m_{y}(t)$, $m_{z}(t)$ are plotted together with the numerical EOSP
(circles) and analytical EOSP, Eq.~\eqref{eq:my_mz_x}, (squares)
predictions, confirming the elliptical precession at $\omega_{p}$
{[}Eq.~\eqref{eq:omega0_x}{]} and the resulting doubling to $2\omega_{p}$
in $m_{x}$ {[}Eq.~\eqref{eq:mx_2omega0}{]}. Note that unlike Fig.~\ref{fig:M_time_2},
the MSP curves here show no resolvable high-frequency fluctuations
beyond $\omega_{p}$ and $2\omega_{p}$. We attribute this to the
much smaller initial deviation from equilibrium used here ($\theta_{p}-\theta_{0}=0.05$,
against the larger tilt underlying Figs.~\ref{fig:Prolate9921} and
\ref{fig:M_time_2})\footnote{We note, on the other hand, that taking large tilts in this case would
drive the system to different energy minima.}: a small-amplitude departure from equilibrium is not expected to
excite the atomic-scale fluctuation modes appreciably \cite{garkac09prb},
so that, unlike for a large-angle tilt, their amplitude stays below
the resolution of the plotted profiles.

We do not treat here the general case of a DC field applied along
an arbitrary direction, which would require locating the (generally
off-axis) equilibrium magnetization by minimizing the energy and expanding
about it in a suitably rotated local frame, along the lines developed
in Sec.~\ref{sec:oblate} for the oblate parallelepiped. For the
prolate geometry the two configurations solved analytically above,
field along the easy axis and field along a hard axis, already sample
the two physically distinct regimes set by the shape anisotropy, so
that a generic-direction treatment would not add further physical
insight here; we therefore defer the general off-axis construction
to Sec.~\ref{sec:oblate} where it cannot be avoided, because the
oblate equilibrium direction has no fixed symmetry axis to fall back
on.

\section{Isolated nanomagnet: oblate parallelepiped}

\label{sec:oblate}

We now consider the oblate structure of Fig.~\ref{fig:shapes} (right),
with a DC field $h$ along $z$, a negative uniaxial anisotropy $k_{2}<0$
(favoring alignment in the $xy$ plane), and $N_{x}=N_{y}\gg N_{z}$.
With $N_{x}=N_{y}\equiv N_{\perp}$ and $\eta_{x}=\eta_{y}\equiv\eta_{\perp}$
as in Sec.~\ref{sec:models}, define $B_{\perp}\equiv2k_{s}/N_{\perp}-\eta_{\perp}$
and $B_{z}\equiv2k_{2}+2k_{s}/N_{z}-\eta_{z}$. The effective field
of Eq.~\eqref{eq:b_EOSP} becomes $\mathbf{b}=h\bm{e}_{z}+B_{z}m_{z}\bm{e}_{z}+B_{\perp}(m_{x}\bm{e}_{x}+m_{y}\bm{e}_{y})-4k_{4}(m_{x}^{3}\bm{e}_{x}+m_{y}^{3}\bm{e}_{y}+m_{z}^{3}\bm{e}_{z})$.
The corresponding energy, written as a function on the unit sphere
by eliminating $m_{x}^{2}+m_{y}^{2}=1-m_{z}^{2}$ in its quadratic
part, 
\begin{equation}
E=-hm_{z}+\frac{1}{2}(B_{\perp}-B_{z})m_{z}^{2}+k_{4}\big(m_{x}^{4}+m_{y}^{4}+m_{z}^{4}\big),\label{eq:E_oblate}
\end{equation}
is used below, together with the spherical parametrization $\mathbf{m}=(\theta,\phi)$,
to obtain the equilibrium conditions and the stiffness constants of
the local-frame expansion; $\mathbf{b}$ itself follows directly from
Eq.~\eqref{eq:b_EOSP} and is not an unconstrained gradient of $E$,
since the elimination above already removes the explicit $m_{x},m_{y}$-dependence
of the quadratic part.

\subsection{Equilibrium}

Here again, we write $\mathbf{m}=(\theta,\phi)$ in spherical coordinates
and then, setting $\partial E/\partial\theta=\partial E/\partial\phi=0$,
we obtain the two equilibrium conditions 
\begin{subequations}
\begin{align}
h & -(B_{\perp}-B_{z})\cos\theta_{0}\nonumber \\
 & +4k_{4}\cos\theta_{0}\Big[(\cos^{4}\phi_{0}+\sin^{4}\phi_{0})\sin^{2}\theta_{0}-\cos^{2}\theta_{0}\Big]=0,\label{eq:eq1_oblate}\\
 & -k_{4}\sin^{4}\theta_{0}\sin(4\phi_{0})=0.\label{eq:eq2_oblate}
\end{align}
\end{subequations}
 Equation~\eqref{eq:eq2_oblate} forces $\phi_{0}$ to lie on a symmetry
axis ($\phi_{0}=0,\pi/2,\dots$) or diagonal ($\phi_{0}=\pi/4,3\pi/4,\dots$)
of the in-plane fourfold anisotropy. Then, the sign of $k_{4}$ determines
which of these is a genuine energy minimum, rather than a saddle point,
through the stability of $K_{x'},K_{y'}$ {[}see below{]}.

\subsection{Local-frame expansion}

Unlike the prolate case of Sec.~\ref{sec:prolate}, where the field
was applied along one of the shape/crystal symmetry axes ($z$ or
$x$), so that the small-amplitude expansion could be carried out
directly in the fixed frame, here the equilibrium direction $(\theta_{0},\phi_{0})$
is set by the competition between $h$, $B_{\perp}-B_{z}$, and $k_{4}$
{[}Eqs.~\eqref{eq:eq1_oblate}-\eqref{eq:eq2_oblate}{]}, which need
not coincide with $x$, $y$, or $z$. Consequently, to describe the
free precession and nutation of $\mathbf{m}$ about this generic equilibrium,
we introduce a rotated local frame $(x',y',z')$ with $z'$ chosen
\emph{along the equilibrium magnetization (equivalently, the effective
field) itself}, rather than along a fixed laboratory axis. Doing so
serves two purposes. First, it makes a small-amplitude expansion possible
at all: in this frame, and only in this frame, the transverse components
$m_{x'},m_{y'}$ directly measure the (small) deviation of $\mathbf{m}$
away from equilibrium during the free precession considered here,
so that $m_{x'},m_{y'}\ll1$ and $m_{z'}\simeq1-\tfrac{1}{2}(m_{x'}^{2}+m_{y'}^{2})$
can be eliminated order by order, exactly as $m_{x}\simeq1-\tfrac{1}{2}(m_{y}^{2}+m_{z}^{2})$
did for the field-along-$x$ case of Sec.~\ref{sec:prolate_x}. Second,
it isolates the two transverse degrees of freedom that actually precess,
so that expanding the energy $E$ to second order in $m_{x'},m_{y'}$
produces a genuine $2\times2$ quadratic (harmonic-oscillator) form,
given below. Then, its stiffness constants $K_{x'},K_{y'}$ and off-diagonal
term $K_{xy}$ (also given below) fix the precession frequency {[}see
Sec.~\ref{sec:oblate_omega0}{]}. Concretely, we rotate to $(x',y',z')$
with $z'$ along the equilibrium direction $(\theta_{0},\phi_{0})$,
\begin{align}
m_{x} & =\cos\phi_{0}(\cos\theta_{0}m_{x'}+\sin\theta_{0}m_{z'})-\sin\phi_{0}m_{y'},\nonumber \\
m_{y} & =\sin\phi_{0}(\cos\theta_{0}m_{x'}+\sin\theta_{0}m_{z'})+\cos\phi_{0}m_{y'},\nonumber \\
m_{z} & =-\sin\theta_{0}m_{x'}+\cos\theta_{0}m_{z'},\label{eq:local_frame}
\end{align}
with $m_{x'},m_{y'}\ll1$ and $m_{z'}\simeq1-\tfrac{1}{2}(m_{x'}^{2}+m_{y'}^{2})$.
Substituting into Eq.~\eqref{eq:E_oblate} and expanding to second
order gives 
\begin{align}
E & \simeq E_{\mathrm{eq}}+E_{1}m_{x'}+E_{2}m_{y'}\nonumber \\
 & \quad+\tfrac{1}{2}K_{x'}m_{x'}^{2}+\tfrac{1}{2}K_{y'}m_{y'}^{2}+K_{xy}m_{x'}m_{y'},\label{eq:E_local}
\end{align}
with 
\begin{subequations}
\begin{align}
K_{x'} & =h\cos\theta_{0}-(B_{\perp}-B_{z})\cos2\theta_{0}\nonumber \\
 & \quad+2k_{4}\Big[-\tfrac{1}{4}\cos2\theta_{0}-\tfrac{7}{4}\cos4\theta_{0}\nonumber \\
 & \quad+\tfrac{1}{2}\cos4\phi_{0}\sin^{2}\theta_{0}+\cos2\theta_{0}\cos4\phi_{0}\sin^{2}\theta_{0}\Big],\label{eq:Kx_oblate}\\
K_{y'} & =h\cos\theta_{0}-(B_{\perp}-B_{z})\cos^{2}\theta_{0}\nonumber \\
 & \quad+2k_{4}\Big[-\tfrac{9}{16}-\cos2\theta_{0}-\tfrac{7}{16}\cos4\theta_{0}\nonumber \\
 & \quad-\tfrac{7}{4}\cos4\phi_{0}\sin^{2}\theta_{0}+\tfrac{1}{4}\cos2\theta_{0}\cos4\phi_{0}\sin^{2}\theta_{0}\Big],\label{eq:Ky_oblate}\\
K_{xy} & =-3k_{4}\sin^{2}\theta_{0}\cos\theta_{0}\sin(4\phi_{0}),\label{eq:Kxy_oblate}
\end{align}
\end{subequations}
 and $E_{1}\propto\partial E/\partial\theta|_{0}$, $E_{2}=-k_{4}\sin^{3}\theta_{0}\sin(4\phi_{0})\propto\partial E/\partial\phi|_{0}$,
both of which vanish identically once Eqs.~\eqref{eq:eq1_oblate}-\eqref{eq:eq2_oblate}
are imposed exactly.

\subsection{Precession frequency, general form}

\label{sec:oblate_omega0}

As mentioned above, the dynamics generated by Eq.~\eqref{eq:E_local}
through Eq.~\eqref{eq:LLE_EOSP} is that of a two-dimensional harmonic
oscillator with, in general, a nonzero off-diagonal stiffness $K_{xy}$.
Linearizing the Landau-Lifshitz equation and diagonalizing the resulting
$2\times2$ system shows that the precession frequency is given by
the determinant of the stiffness matrix in the local tangent plane
(the magnetic analog of the Smit-Beljers ferromagnetic-resonance formula~\cite{SmitBeljers1955,kacsch07epjb,gurmel96crcpress}):
\begin{equation}
\omega_{p}=\sqrt{K_{x'}K_{y'}-K_{xy}^{2}}.\label{eq:omega0_oblate_general}
\end{equation}
Indeed, this form is required by the physical condition that $\omega_{p}$
be independent of the (arbitrary) choice of orthogonal axes $x',y'$
within the tangent plane; $K_{x'}K_{y'}$ alone does not have this
property, whereas the determinant does. Since $K_{xy}\propto\sin(4\phi_{0})$
{[}Eq.~\eqref{eq:Kxy_oblate}{]}, it vanishes identically whenever
$(\theta_{0},\phi_{0})$ satisfies the exact equilibrium condition
Eq.~\eqref{eq:eq2_oblate}, in which case Eq.~\eqref{eq:omega0_oblate_general}
reduces to the simple form 
\begin{equation}
\omega_{p}=\sqrt{K_{x'}K_{y'}}.\label{eq:omega0_oblate_simple}
\end{equation}
For all the oblate systems studied below, $\phi_{0}=\pi/4$ exactly,
so Eq.~\eqref{eq:omega0_oblate_simple} applies without further approximations.
Note that the general form \eqref{eq:omega0_oblate_general} is, however,
required whenever the equilibrium direction is displaced away from
a symmetry axis or diagonal of the in-plane anisotropy; in particular
for the cylindrical structures of Sec.~\ref{sec:cylinder}, where
an additional cross-anisotropy term breaks this symmetry.

The dynamical solution in the local frame is (for $K_{xy}=0$), 
\begin{align}
m_{x'}(\tau) & =m_{x'}(0)\cos(\omega_{p}\tau)-m_{y'}(0)\sqrt{\tfrac{K_{y'}}{K_{x'}}}\sin(\omega_{p}\tau),\nonumber \\
m_{y'}(\tau) & =m_{y'}(0)\cos(\omega_{p}\tau)+m_{x'}(0)\sqrt{\tfrac{K_{x'}}{K_{y'}}}\sin(\omega_{p}\tau),\label{eq:mxp_myp}
\end{align}
with initial conditions, for a perturbation $(\theta_{p},\phi_{p})$
away from equilibrium, 
\begin{align}
m_{x'}(0) & =\sin\theta_{p}\cos\theta_{0}\cos(\phi_{p}-\phi_{0})-\cos\theta_{p}\sin\theta_{0},\nonumber \\
m_{y'}(0) & =\sin\theta_{p}\sin(\phi_{p}-\phi_{0}).\label{eq:ic_oblate}
\end{align}

\subsection{Comparison with MSP}
\label{sec:oblate_MSP}
\begin{figure}[t]
\centering\includegraphics[width=0.48\textwidth]{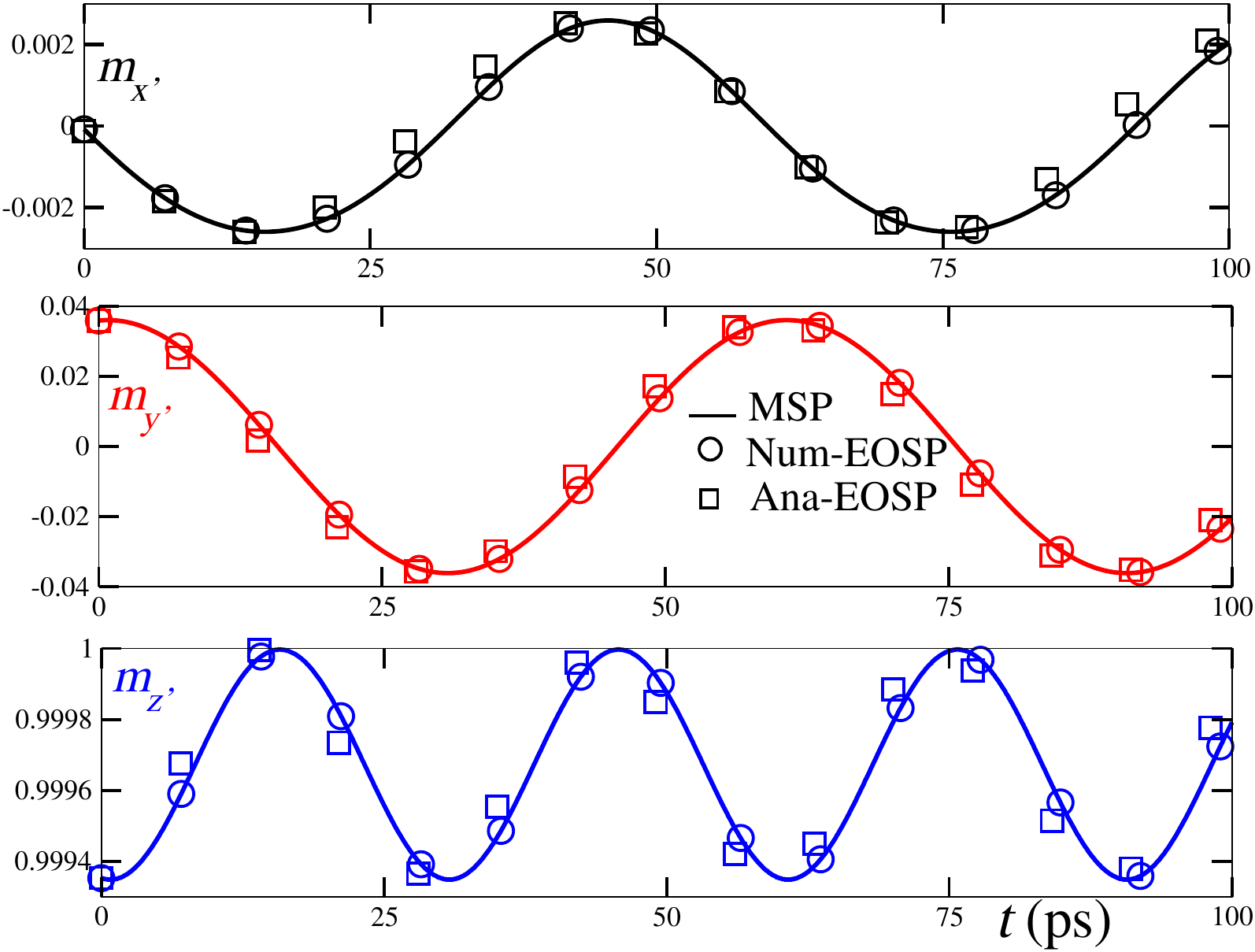} \caption{Oblate parallelepiped, $h=0.005$, $k_{c}=-0.001$, $k_{s}=0.01$:
MSP (lines) vs.\ numerical EOSP (circles) and analytical EOSP (squares), time profiles $m_{x}(t),m_{y}(t),m_{z}(t)$
in the frame local to the equilibrium direction, for $\varepsilon=0.95$. }
\label{fig:Oblate_Goodmin}
\end{figure}

For $h=0.005$, $k_{c}=-0.001$, $k_{s}=0.01$, $N_{x}=N_{y}=25$,
$N_{z}=9$, the MSP equilibrium is $\mathbf{m}_{0}=(0.652364,0.63867,0.40807)$,
corresponding to $\phi_{0}=\pi/4$ as anticipated above. Matching
the MSP and EOSP time profiles requires an empirical fourth-order
anisotropy constant $k_{4}=\varepsilon k_{s}^{2}/6$ with $\varepsilon=0.95\pm0.05$.
With this value, Eqs.~\eqref{eq:mxp_myp} reproduce the correct oscillation
amplitude, as can be seen in Fig. \ref{fig:Oblate_Goodmin} showing the MSP and EOSP time profiles obtained in the local frame.

\section{Cylindrical nanomagnet}

\label{sec:cylinder}

We now turn to an oblate structure with a circular cross section. Accordingly, we consider a cylinder of radius $R=N_{\perp}/2$
and height $L_{z}=N_{z}$, built, as before, on a simple cubic lattice.
For instance, we take $\mathcal{N}=3969$ spins, obtained from a parent $N_{x}=N_{y}=25$, $N_{z}=9$ parallelepiped of 5625 spins.

\subsection{Surface-induced cross terms}
\label{sec:cylinder_cross}

Two distinct surface-anisotropy contributions must be distinguished
(see \textit{e.g.}, Ref. \cite{Garanin_PhysRevB.98.054427}): a first-order
term $\mathcal{H}_{SA}^{(1)}$, obtained directly from the rigid (non-relaxed)
spin configuration by counting the missing nearest-neighbor bonds
at each surface site, and a second-order term $\mathcal{H}_{SA}^{(2)}$,
arising from the non-collinear relaxation $\bm{\psi}(\mathbf{r})$
of the surface spins and requiring the solution of Laplace's equation
$\Delta\bm{\psi}=0$\cite{AdamsEtal_ps23}. This second contribution
is what leads to the quartic term in the energy, or the last term
in the effective field \eqref{eq:b_EOSP}, with coefficient $k_{4}$\cite{garkac03prl,kachkachi07j3m,AdamsEtal_ps23}.

\subsubsection{First order: exact linear-field renormalization}

Néel's surface anisotropy model (NSA) translates the effect of missing
neighbors into an on-site effective anisotropy whose easy axis direction
depends on the remaining neighbors. For example, in a box-shaped particle
with underlying simple-cubic lattice, the NSA energy $(k_{s}/2)\sum_{i=1}^{\mathcal{N}}\sum_{j=1}^{z_{i}}\big(\bm{s}_{i}\cdot\bm{e}_{ij}\big)^{2}$
leads to i) the constant $k_{s}$ for a corner site, ii) $k_{s}+k_{s}s_{x}^{2}$
for a site on an edge, \textit{e.g.}, in the x direction, iii) $k_{s}-k_{s}s_{z}^{2}$
for a site on the $xy$ facet. Consequently, summing the NSA energy
over the whole box-shaped nanomagnet, using $s_{x}^{2}+s_{y}^{2}+s_{z}^{2}=1$
and dropping irrelevant constants, yields 
\begin{align}
\mathcal{H}_{SA}^{(1)}=-k_{s}\big(N_{y}N_{z}s_{x}^{2}+N_{z}N_{x}s_{y}^{2}+N_{x}N_{y}s_{z}^{2}\big),\label{eq:HSA_box}
\end{align}

Because $\mathcal{N}=N_{x}N_{y}N_{z}$ for a rectangular box, the
coefficient of $s_{x}^{2}$ per spin reduces to $k_{s}N_{y}N_{z}/\mathcal{N}=k_{s}/N_{x}$,
which is the same normalization used, \textit{e.g.}, in Eq. \eqref{eq:b_EOSP}
\textit{et seq}.

The same direct bond count applies to the cylinder: for the circular
cross section obtained by keeping the lattice sites within a radius
$R=(N_{\perp}-1)/2$ of the axis, each of the $N_{\perp}$ rows of
the digitized disk has, by the convexity of the disk, exactly one
missing $+x$ and one missing $-x$ neighbor at its two ends (and,
by symmetry, likewise for $y$), for each of the $N_{z}$ layers.
On the other hand, the two flat bases contribute the usual $2N_{\mathrm{layer}}$
missing $z$-bonds. This gives, exactly, 
\begin{equation}
\mathcal{H}_{SA}^{(1),\mathrm{cyl}}=-k_{s}\big[N_{\perp}N_{z}(s_{x}^{2}+s_{y}^{2})+N_{\mathrm{layer}}s_{z}^{2}\big],\label{eq:HSA_cyl}
\end{equation}
i.e., a per-spin field renormalization $2k_{s}N_{\perp}N_{z}/\mathcal{N}$
along $x,y$ and $2k_{s}N_{\mathrm{layer}}/\mathcal{N}$ along $z$.

Comparing the two results \eqref{eq:HSA_box} and \eqref{eq:HSA_cyl},
we see that the cylinder geometry breaks the $xyz$ symmetry observed
in the box-shaped system.

\subsubsection{Second order: cross terms from the curved surface}

The macroscopic anisotropy generated by the non-collinear relaxation
$\bm{\psi}$ is obtained from\cite{garkac03prl,kachkachi07j3m,AdamsEtal_ps23}
\begin{align}
a\,\frac{\partial\bm{\psi}}{\partial r}\Big|_{r=R} & =\frac{D_{S}}{J}\,\mathbf{f}(\mathbf{v},\mathbf{n}_{\mathrm{lat}}),\nonumber \\
\mathbf{f}(\mathbf{v},\mathbf{n}) & \equiv(\mathbf{n}\cdot\mathbf{v})\big[\mathbf{n}-(\mathbf{n}\cdot\mathbf{v})\mathbf{v}\big],\label{eq:cyl_bvp}
\end{align}
on the lateral surface of unit normal $\mathbf{n}_{\mathrm{lat}}=\cos\theta\,\bm{e}_{x}+\sin\theta\,\bm{e}_{y}$,
together with the analogous condition with $\mathbf{n}=\pm\bm{e}_{z}$
on the two flat bases. Unlike the flat faces of a rectangular box,
$\mathbf{n}_{\mathrm{lat}}$ depends on $\theta$, so $\mathbf{f}(\mathbf{v},\mathbf{n}_{\mathrm{lat}})$
is no longer uniform; its $x$-component, for instance, is 
\begin{align}
f_{x} & =v_{x}\cos^{2}\theta+v_{y}\sin\theta\cos\theta-v_{x}^{3}\cos^{2}\theta\nonumber \\
 & \quad-2v_{x}^{2}v_{y}\sin\theta\cos\theta-v_{x}v_{y}^{2}\sin^{2}\theta,\label{eq:fx_cyl}
\end{align}
which mixes $v_{x}$ and $v_{y}$. This confirms that the curved lateral surface intrinsically generates a cross anisotropy mixing $m_{x}$ and $m_{y}$, justifying the structure of the phenomenological cross term we thus need to add to Eq.~\eqref{eq:b_EOSP},
\begin{align}
\mathbf{b}\to\mathbf{b}-4k_{4}\delta\big(m_{y}m_{x}^{2}+m_{y}^{2}m_{x}\big)(\bm{e}_{x}+\bm{e}_{y})/2.\label{eq:cyl_cross_field}
\end{align}

In order to determine the exact coefficient of the cross term, we
would need to go through the full calculation given in Refs.~\cite{garkac03prl,kachkachi07j3m,AdamsEtal_ps23}.
This is left for future work, and here we retain $\delta=0.6$ as
an empirical fit to the MSP simulations {[}see Fig.~\ref{fig:Oblate_hz_cylinder}
below{]}, with its qualitative origin now established.

More generally, the renormalized quartic constant $k_{4}=\varepsilon\,k_{s}^{2}/6$
used throughout this work is fitted independently for each geometry
($\varepsilon=1$ for the prolate parallelepiped, Sec.~\ref{sec:prolate_z};
$\varepsilon=0.95\pm0.05$ for the oblate parallelepiped, Sec.~\ref{sec:oblate_MSP};
$\varepsilon=0.6$ for the cylinder, below), with no closed-form expression
connecting $\varepsilon$ to a geometric invariant such as the aspect
ratio or the surface-to-volume ratio. The macrospin effective model is therefore, at present, only as predictive as the atomistic simulation used to calibrate it for each shape; identifying such a formula, in the same spirit as the qualitative origin of $\delta$ established above
-- is left for future work. A systematic shape- and size-dependent
validity range for an analogous macrospin description, benchmarked
directly against micromagnetic simulations, has recently been established
for superellipsoidal magnetite nanoparticles by L\'opez-V\'azquez
\emph{et al.}~\cite{lopezvazquezetal26prb}.

\subsection{Comparison with MSP}

\begin{figure}[t]
\centering \includegraphics[width=0.4\textwidth]{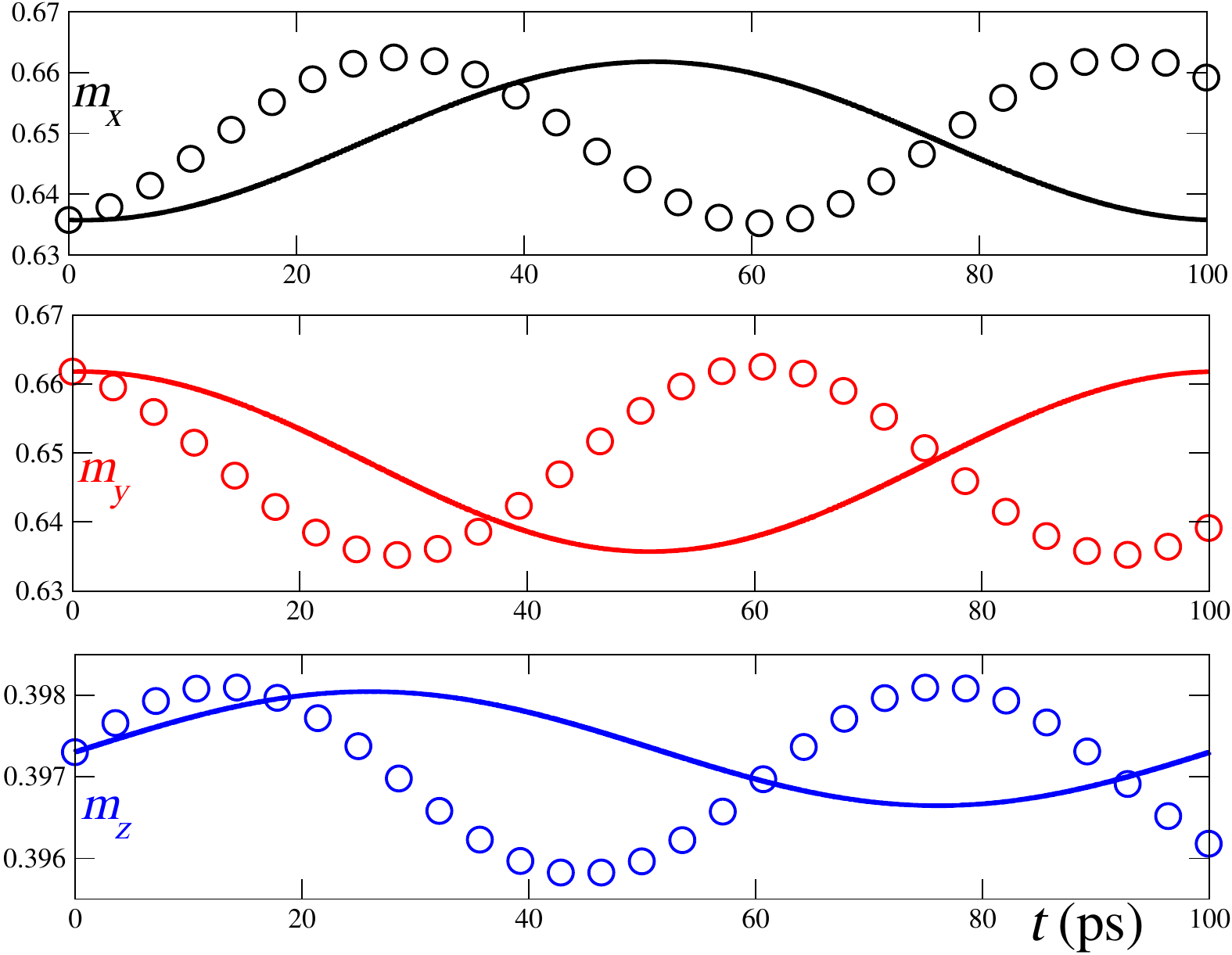}\\
\includegraphics[width=0.4\textwidth]{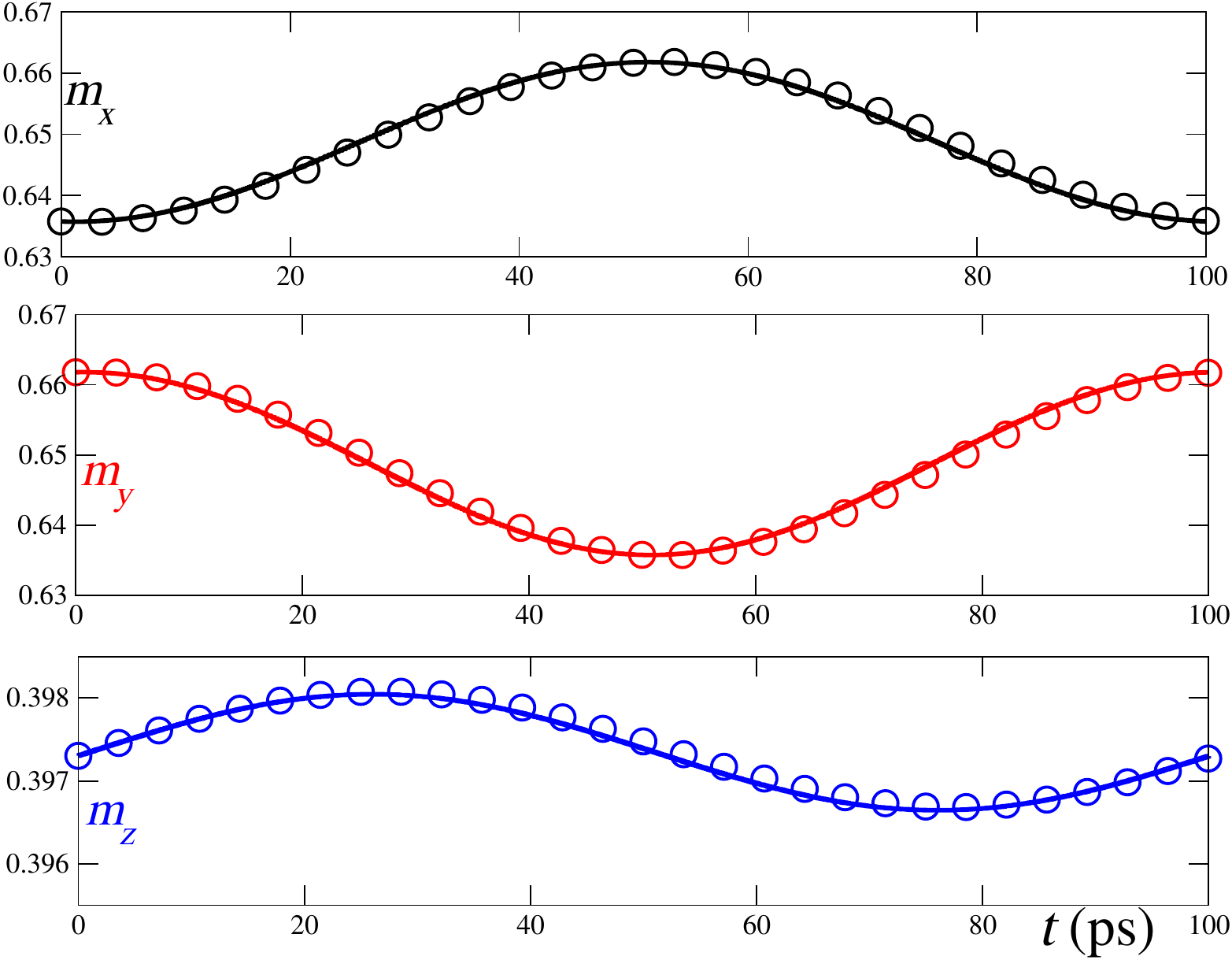}\\
\includegraphics[width=0.4\textwidth]{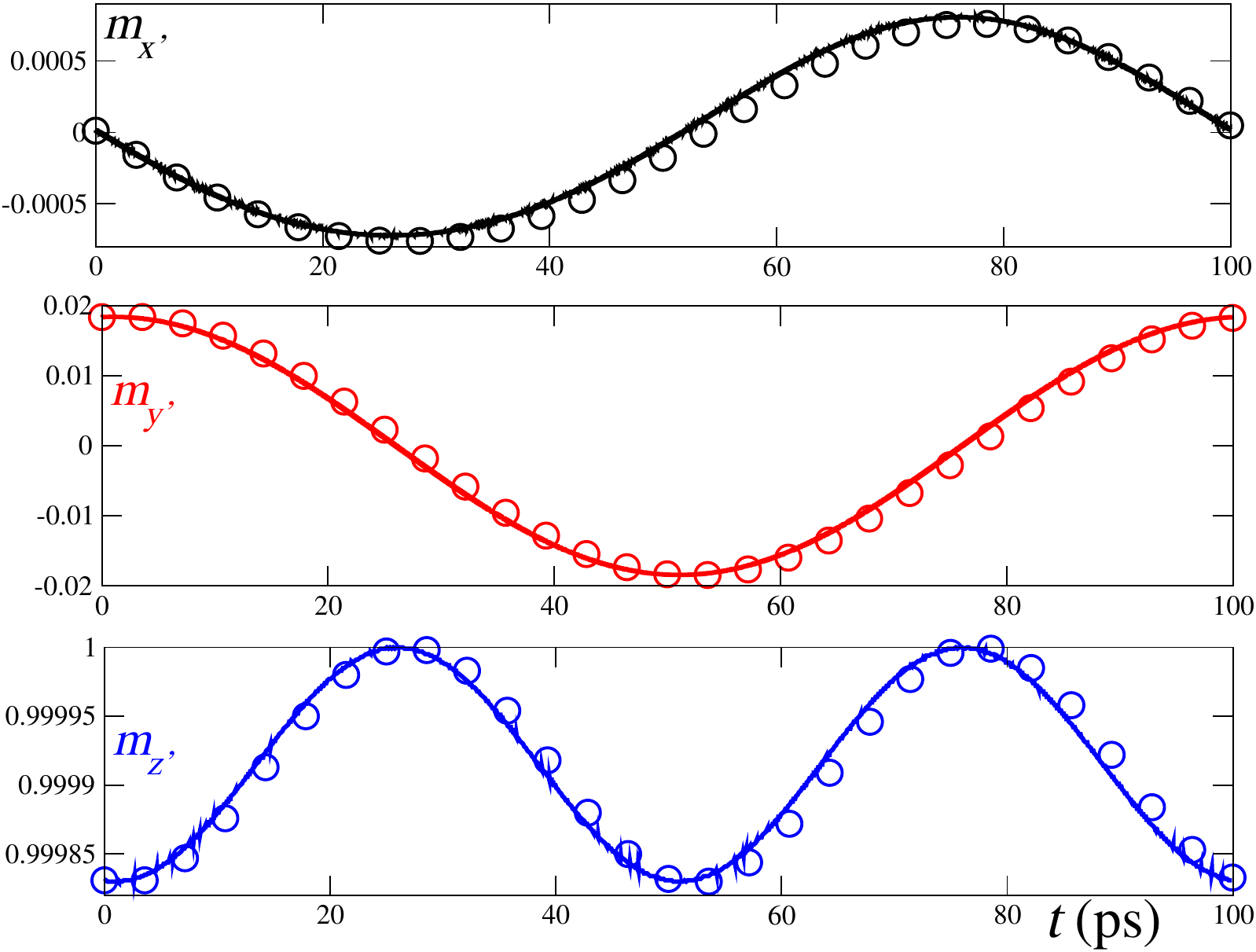} \caption{Cylindrical structure, laboratory-frame MSP vs.\ EOSP/analytical
time profiles $m_{x}(t),~m_{y}(t),\ m_{z}(t)$ without the cross term ($\delta=0$, upper panel) and with $\delta=0.6$ (middle); lower panel: same comparison with $\delta=0.6$ in the frame local to the equilibrium direction.}
\label{fig:Oblate_hz_cylinder} 
\end{figure}

With the exact normalization of Eq.~\eqref{eq:HSA_cyl} and an empirically
adjusted cross-coupling $\delta=0.6$, the results in Fig.~\ref{fig:Oblate_hz_cylinder}
show that the EOSP time profiles reproduce the MSP results for the
cylindrical structure reasonably well, both in the laboratory frame
and in the frame local to the equilibrium direction.

The parameter values used to obtain Fig.~\ref{fig:Oblate_hz_cylinder}
are $h=0.005$, $k_{c}=-0.001$ (so that $k_{2}=(N_{c}/\mathcal{N})k_{c}=-0.000665$),
$k_{s}=0.01$, $k_{4}=0.8k_{s}^{2}/6$, $\delta=0.6$, $D_{x}=D_{y}=0.00321051$,
$D_{z}=0.015579$, $N_{x}=N_{y}=25$, $N_{z}=9$ ($\mathcal{N}=3969$,
$N_{c}=2639$). The relaxed equilibrium direction is $\theta_{0}=1.16213$,
$\varphi_{0}=0.785398$ ($=\pi/4$, as anticipated in Sec.~\ref{sec:oblate});
the dynamics of Fig.~\ref{fig:Oblate_hz_cylinder} is obtained by
displacing the magnetization to $\theta_{p}=1.16222$, $\varphi_{p}=0.805444$
and integrating the free ($\alpha=0$) precession.

\section{Dipolar-coupled dimer: Effect of interaction}

\label{sec:dimers}

As discussed in the introduction, realistic ($1-3$D) assemblies
of nanomagnets are pair-wise interacting systems, with the building brick being the dimer. Accordingly, we consider such an elementary system
and build on the dipolar-coupled nanomagnets in the macrospin formalism
of Franco et al.~\cite{francoetal14jap}, who derived the analytical
precession frequency of two dipolarly coupled nanomagnets for several
field/easy-axis geometries. We extend their treatment in two steps.
We first work within their model as originally formulated and derive
analytically the frequencies of the higher-order (nutation) modes
that accompany the precession mode, which were not addressed in Ref.~\cite{francoetal14jap}.
We then extend the model itself by incorporating the shape-induced
surface (quartic, $k_{4}$) anisotropy and the demagnetizing field
derived for the isolated nanomagnet in Secs.~\ref{sec:models}-\ref{sec:cylinder},
so as to connect the dipolar-coupled dimer to the single-nanomagnet
results obtained earlier in this work (Sec.~\ref{sec:dimer_k4}).

\subsection{General framework}

\label{sec:dimer_general}

\begin{figure}[t]
\centering \includegraphics[width=1\columnwidth]{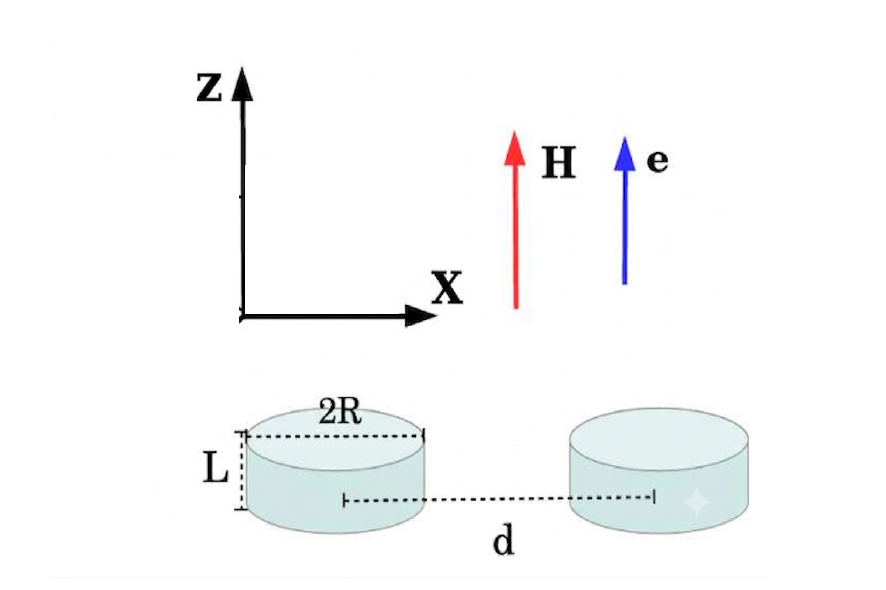} \caption{Two nanomagnets separated by a center-to-center vector $\bm{e}_{12}$,
coupled through the dipolar interaction.}
\label{fig:Dimere} 
\end{figure}

We consider two nanomagnets $\mathbf{m}_{1},\mathbf{m}_{2}$ (Fig.~\ref{fig:Dimere}),
aligned along the $x$ axis and separated by a distance $d$, each
carrying a uniaxial anisotropy $k$ along $\bm{e}_{1},\bm{e}_{2}$
respectively, and both subjected to a DC field $h$ along $\bm{e}_{h}$.
The total energy of this system is\cite{francoetal14jap} 
\begin{align}
E= & -2h\big[\mathbf{m}_{1}\cdot\bm{e}_{h}+\mathbf{m}_{2}\cdot\bm{e}_{h}\big]-k\big[(\mathbf{m}_{1}\cdot\bm{e}_{1})^{2}+(\mathbf{m}_{2}\cdot\bm{e}_{2})^{2}\big]\nonumber \\
 & +\xi\Big[\mathbf{m}_{1}\cdot\mathbf{J}\cdot\mathbf{m}_{2}-3\psi(\mathbf{m}_{1}\cdot\bm{e}_{12})(\mathbf{m}_{2}\cdot\bm{e}_{12})\Big],\label{eq:E_dimer}
\end{align}
with $\bm{e}_{12}$ being the unit vector joining the two nanomagnets,
and the two moments evolve under coupled Landau-Lifshitz equations
$\dot{\mathbf{m}}_{i}=-\mathbf{m}_{i}\times\mathbf{h}_{\mathrm{eff},i}$,
$\mathbf{h}_{\mathrm{eff},i}=-\delta E/\delta\mathbf{m}_{i}$. Following
the coarse-grained treatment of extended (non point-dipole) magnetic
volumes by Franco, Déjardin, and Kachkachi~\cite{francoetal14jap} (see also references therein),
the coupling strength is 
\begin{equation}
\xi=\frac{\mu_{0}}{4\pi}\frac{M^{2}V}{d^{3}K}\,I_{d}(\varsigma,\tau),
\end{equation}
with 
\begin{equation}
I_{d}(\varsigma,\tau)=16\varsigma^{2}\tau\int_{0}^{\infty}\frac{dq}{q^{2}}J_{1}^{2}(q)J_{1}(2\varsigma\tau q)\Big[1-\frac{1-e^{-2q\tau}}{2q\tau}\Big],
\end{equation}
$\varsigma=d/L$, $\tau=L/2R$, $V=\pi R^{2}L$, and the coupling
matrix $\mathbf{J}=\mathrm{diag}(1,1,\Phi)$ anisotropic along $\bm{e}_{12}$,
with 
\begin{align}
\Phi(\varsigma,\tau) & =\frac{J_{d}(\varsigma,\tau)}{I_{d}(\varsigma,\tau)},\nonumber \\
J_{d}(\varsigma,\tau) & =16\varsigma^{3}\tau\int_{0}^{\infty}\frac{dq}{q^{2}}J_{1}^{2}(q)J_{0}(2\varsigma\tau q)(1-e^{-2q\tau}).
\end{align}
The scalar $\psi$ entering Eq.~\eqref{eq:E_dimer} is a distinct
function of the same shape integrals, related to $\Phi$ by $\psi=(2+\Phi)/3$~\cite{francoetal14jap}.

As was done in the previous sections, the equilibrium
positions $\mathbf{m}_{i}^{0}$ are found by adding a damping term
to the Landau-Lifshitz equation, letting the system relax, and then
removing the damping and applying a small displacement to observe
the free precession/nutation dynamics. In the following, we will consider
a few system configurations that are relevant to experiments regarding
the relative orientation of the field with respect to the anisotropy
axes and to the dimer's bond.

When numerical values are needed, we will use the physical parameters of FeV disks studied in Refs.~\cite{pigeauetal12prl,naletovetal10prb} with: $\mu_{0}=4\pi\times10^{-7}\,\mathrm{H\,m^{-1}}$, $M_{s}=1.45\times10^{6}\,\mathrm{A/m}$,
$d=800\,\mathrm{nm}$, $K=4.1\times10^{4}\,\mathrm{J\,m^{-3}}$, $L=26.7\,\mathrm{nm}$,
$R=300\,\mathrm{nm}$.

\subsection{Normal configuration: field and anisotropy perpendicular to the bond}

\label{sec:dimer_z} 
\begin{figure}[t]
\centering \includegraphics[width=1\columnwidth]{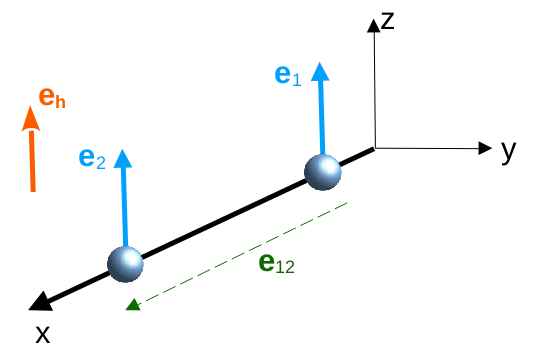}
\caption{Two nanomagnets separated by a center-to-center vector $\bm{e}_{12}$,
with easy axes and applied field normal to the dimer bond.}
\label{fig:HorizDimer_paral} 
\end{figure}

With $\bm{e}_{h}=\bm{e}_{1}=\bm{e}_{2}=\bm{e}_{z}$ and $\bm{e}_{12}=\bm{e}_{x}$
{[}see Fig.~\ref{fig:HorizDimer_paral}{]}, the equilibrium state
is $\mathbf{m}_{1}^{0}=\mathbf{m}_{2}^{0}=(0,0,1)$ and, using $\mathbf{J}=\mathrm{diag}(1,1,\Phi)$
and $\psi=(2+\Phi)/3$ {[}so that $-(\xi-3\xi\psi)=\xi(1+\Phi)${]},
the effective field reduces, to 
\begin{equation}
\mathbf{H}_{1}=\Big(\xi(1+\Phi)m_{2x},\,-\xi m_{2y},\,2h+2km_{1z}-\xi\Phi m_{2z}\Big).\label{eq:H_dimer_z}
\end{equation}

Then, linearizing about $m_{1z}\simeq m_{2z}\simeq1$ with $H_{0}\equiv2h+2k-\xi\Phi$
and combining the two moments into symmetric/antisymmetric transverse
modes $m_{x}^{\pm}=m_{1x}\pm m_{2x}$, $m_{y}^{\pm}=m_{1y}\pm m_{2y}$
yields two independent harmonic oscillators of frequency 
\begin{subequations}
\begin{align}
\omega_{+} & =\sqrt{(H_{0}+\xi)\big[H_{0}-\xi(1+\Phi)\big]},\label{eq:omegap_dimer_z}\\
\omega_{-} & =\sqrt{(H_{0}-\xi)\big[H_{0}+\xi(1+\Phi)\big]}.\label{eq:omegam_dimer_z}
\end{align}
\end{subequations}

\begin{figure}[t]
\centering \includegraphics[width=0.4\textwidth]{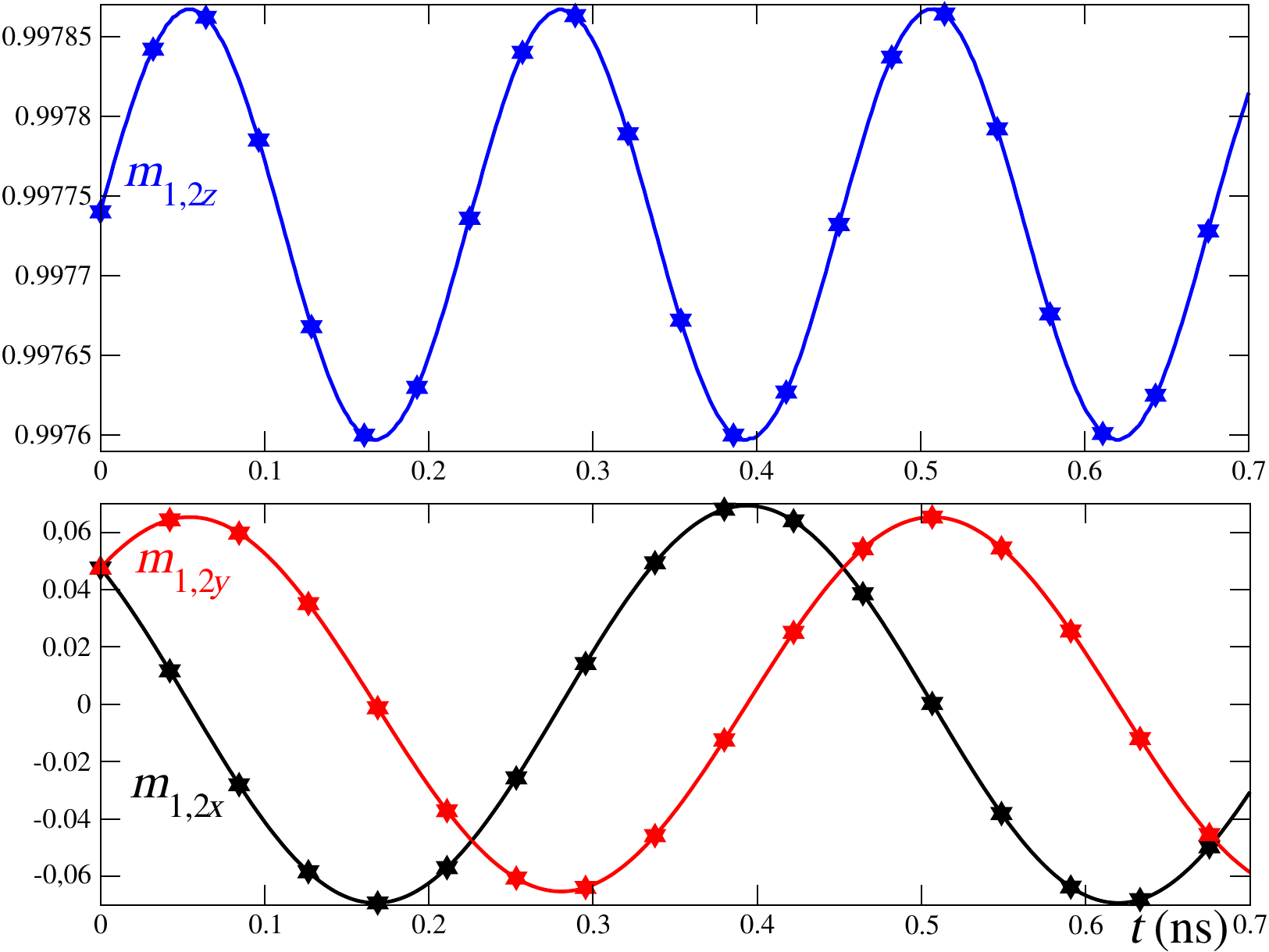}\hfill{}\includegraphics[width=0.4\textwidth]{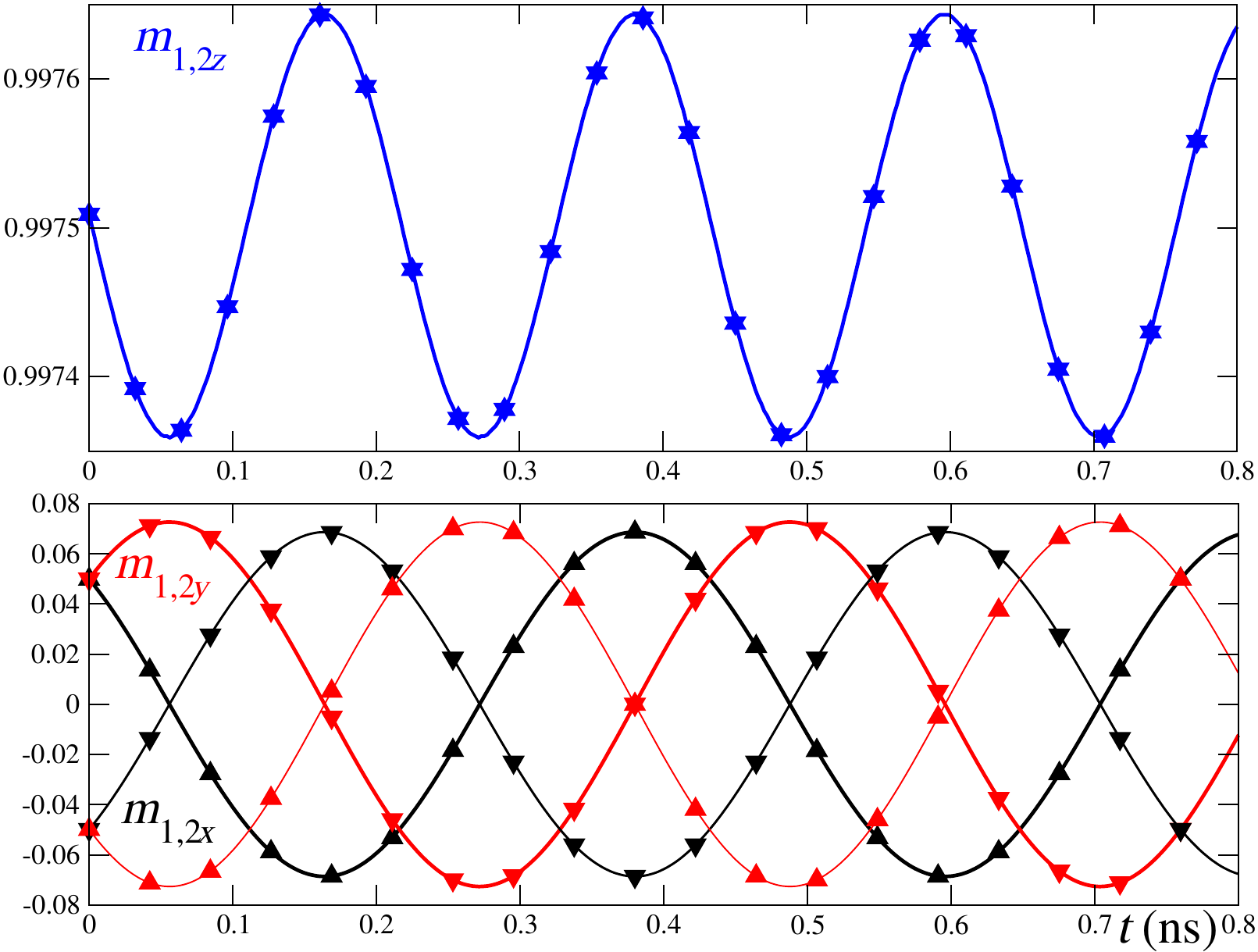}\hfill{}\includegraphics[width=0.4\textwidth]{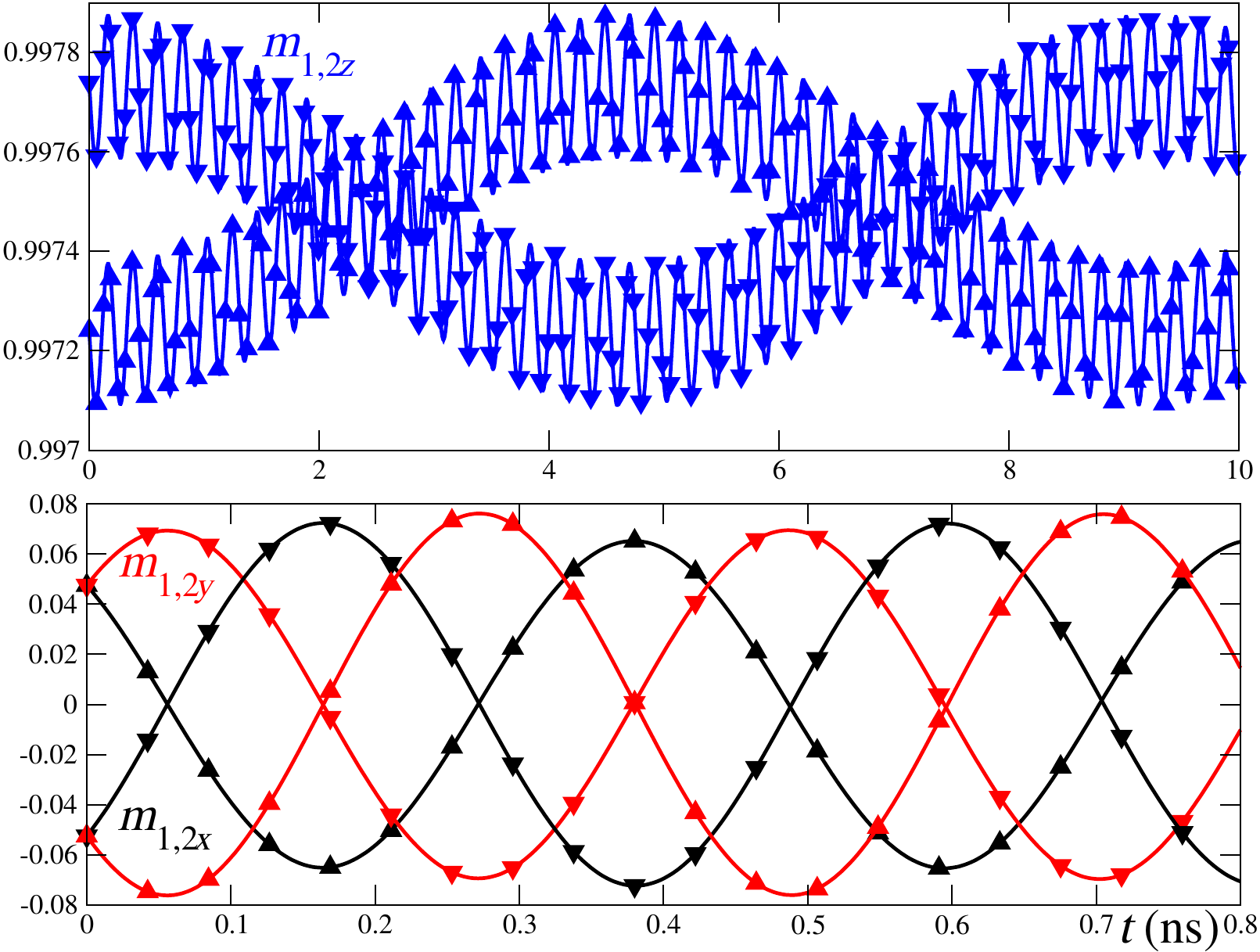}
\caption{Time profiles $m_{1,2x}(t)$ (black), $m_{1,2y}(t)$ (red) and $m_{1,2z}(t)$
(blue) for the dimer, with field and anisotropy along $z$, $h=0.5$,
$k=1$, $\xi=0.1$. Upper panel: symmetric perturbation ($\varepsilon=0.05$),
which excites only $\omega_{+}$. Middle: antisymmetric perturbation
without $z$ component ($\varepsilon=0.05$), which excites only
$\omega_{-}$ ($\omega_{n1}\equiv2\omega_{-}$). Lower: antisymmetric
transverse perturbation with $z$ components shifted as well
($\varepsilon=0.05$), mixing the symmetric and antisymmetric
contributions, so that $\omega_{n2}\equiv|\omega_{+}-\omega_{-}|$
appears.}
\label{fig:Dimer_profiles} 
\end{figure}

We now compare the dynamics following three qualitatively different
initial perturbations of the equilibrium $\mathbf{m}_{1}^{0}=\mathbf{m}_{2}^{0}=(0,0,1)$,
each renormalised to $|\mathbf{m}|=1$ (Fig.~\ref{fig:Dimer_profiles}).
A \emph{symmetric} tilt, $\mathbf{m}_{1,2}(0)=(\varepsilon,\varepsilon,1+\varepsilon)$,
leaves the two moments in identical states and excites only the symmetric
mode $\omega_{+}$ (upper panel); the nonlinear term $m_{1z}(t)\simeq1-\tfrac{1}{2}[m_{1x}(t)^{2}+m_{1y}(t)^{2}]$
then produces a second harmonic, $2\omega_{+}$, at order $\varepsilon^{2}$.
An \emph{antisymmetric} tilt confined to the transverse plane, $\mathbf{m}_{1,2}(0)=(\pm\varepsilon,\pm\varepsilon,1)$,
excites only the antisymmetric mode $\omega_{-}$ (middle panel), giving
the combination frequency $\omega_{n1}\equiv2\omega_{-}$.

If instead the same opposite-sign transverse tilt is combined with
the $z$-shift of the symmetric case, $\mathbf{m}_{1,2}(0)=(\pm\varepsilon,\pm\varepsilon,1\pm\varepsilon)$,
the two vectors no longer have equal norm, and renormalising them
back onto the unit sphere mixes a small symmetric component into
the perturbation, at order $\varepsilon^{2}$. Both modes are then
excited together (lower panel), and their beat yields a second combination
frequency,
\begin{equation}
\omega_{n2}=\left|\omega_{+}-\omega_{-}\right|,
\end{equation}
which appears in the spectrum alongside $\omega_{\pm}$.

Note that the frequency $\omega_{n2}$ vanishes identically for a
noninteracting dimer, \textit{i.e.}, when $\xi=0$, since $\omega_{+}=\omega_{-}=H_{0}=2h+2k$
in that limit. To first order in $\xi/H_{0}$, 
\begin{equation}
\omega_{n1}\simeq4h+4k-\xi\Phi,\qquad\omega_{n2}\simeq\xi\Phi,\label{eq:omegan_dimer_z_DL}
\end{equation}
so that, at this order, $\omega_{n2}$ is independent of the DC field
and of the anisotropy constant, and grows linearly with the dipolar
coupling $\xi$. Table~\ref{tab:dimer_z} gives the frequencies in
GHz, using $f=\omega/(2\pi\tau_{0})$ with $\tau_{0}=M_{s}/(\gamma K)$,
for $k=1$, $h=0.5$, $\xi=0.1$, the same parameters as Table~\ref{tab:dimer_x}
for the parallel configuration, to allow a direct comparison between
the two.

\begin{table}
\caption{Numerical versus analytical frequencies for the three initial conditions
of Fig.~\ref{fig:Dimer_profiles} (upper, middle, lower panels),
for $k=1$, $h=0.5$, $\xi=0.1$, $\Phi\simeq1.33$, with $f=\omega/(2\pi\tau_{0})$
and $\tau_{0}=0.201$\,ns.}
\label{tab:dimer_z} 
\begin{ruledtabular}
\begin{tabular}{llcc}
Panel  & Frequency (GHz) & Numerical  & Analytical \tabularnewline
\hline 
Upper & $f_{+}$  & 2.21  & 2.21 \tabularnewline
 & $2f_{+}$  & 4.43  & 4.43 \tabularnewline
Middle & $f_{-}$  & 2.32  & 2.32 \tabularnewline
 & $f_{n1}=2f_{-}$  & 4.64  & 4.64 \tabularnewline
Lower & $f_{+}$  & 2.21  & 2.21 \tabularnewline
 & $f_{-}$  & 2.32  & 2.32 \tabularnewline
 & $f_{n2}=|f_{+}-f_{-}|$  & 0.11  & 0.11 \tabularnewline
\end{tabular}
\end{ruledtabular}

\end{table}

\subsection{Parallel configuration: field and anisotropy along the bond}

\label{sec:dimer_x} 
\begin{figure}[t]
\centering \includegraphics[width=1\columnwidth]{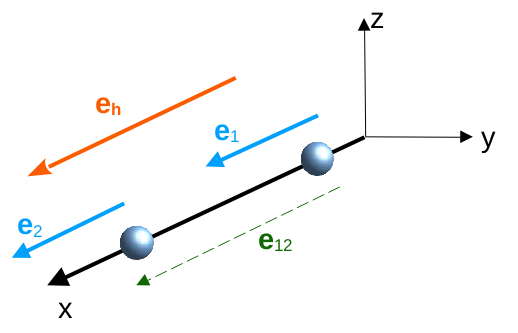}
\caption{Two nanomagnets separated by a center-to-center vector $\bm{e}_{12}$,
with easy axes and applied field along the dimer bond.}
\label{fig:HorizDimer_long} 
\end{figure}

For $\bm{e}_{h}=\bm{e}_{1}=\bm{e}_{2}=\bm{e}_{12}=\bm{e}_{x}$ {[}see
Fig.~\ref{fig:HorizDimer_long}{]}, the equilibrium state is $\mathbf{m}_{1}^{0}=\mathbf{m}_{2}^{0}=(1,0,0)$
and $\mathbf{H}_{1}=\big(2h+2km_{1x}+\xi(1+\Phi)m_{2x},\,-\xi m_{2y},\,-\xi\Phi m_{2z}\big)$,
with $H_{0}\equiv2h+2k+\xi(1+\Phi)$. The same symmetric/antisymmetric
decomposition yields 
\begin{subequations}
\begin{align}
\omega_{+} & =\sqrt{(H_{0}+\xi)(H_{0}+\xi\Phi)}\nonumber \\
 & =\sqrt{\big(2h+2k+2\xi+\xi\Phi\big)\big(2h+2k+\xi+2\xi\Phi\big)},\label{eq:omegap_dimer_x}\\
\omega_{-} & =\sqrt{(H_{0}-\xi)(H_{0}-\xi\Phi)}\nonumber \\
 & =\sqrt{(2h+2k+\xi)(2h+2k+\xi\Phi)},\label{eq:omegam_dimer_x}
\end{align}
\end{subequations}
 Eq.~\eqref{eq:omegam_dimer_x} coincides with the result of Ref.~\cite{francoetal14jap}.

To first order in $\xi/H_{0}$, 
\begin{equation}
\omega_{+}\simeq2h+2k+\tfrac{3}{2}(1+\Phi)\xi,\qquad\omega_{-}\simeq2h+2k+\tfrac{1}{2}(1+\Phi)\xi,
\end{equation}
so that 
\begin{align}
\omega_{n1} & =2\omega_{-}\simeq4h+4k+(1+\Phi)\xi,\nonumber \\
\omega_{n2} & =\omega_{+}-\omega_{-}\simeq(1+\Phi)\xi.\label{eq:omegan_dimer_x_DL}
\end{align}

The numerical values of Table~\ref{tab:dimer_x} are obtained for
the same antisymmetric tilt combined with a longitudinal shift as
in Sec.~\ref{sec:dimer_z}, i.e, $\mathbf{m}_{1,2}(0)=(1\pm\varepsilon,\pm\varepsilon,\pm\varepsilon)$ . The renormalisation again mixes the symmetric and antisymmetric
contributions, so that both modes are excited, giving $\omega_{n1}=2\omega_{-}$
together with the beat $\omega_{n2}=|\omega_{+}-\omega_{-}|$. Table~\ref{tab:dimer_x}
illustrates this for $k=1$, $h=0.5$, $\xi=0.1$.

\begin{table}
\caption{Numerical vs. first-order analytical precession and nutation frequencies
for $k=1$, $h=0.5$, $\xi=0.1$, $\Phi\simeq1.33$.}
\label{tab:dimer_x}  
\begin{ruledtabular}
\begin{tabular}{ccc}
 & Numerical   & Analytical (1st order) \tabularnewline
\hline 
$f_{+}=f_{p}$ (GHz)   & 2.46   & 2.47 \tabularnewline
$f_{n1}$ (GHz)  & 4.97  & 4.93\tabularnewline
$f_{n2}$ (GHz)  & 0.18  & $(1+1.33)\,\xi/\tau_{0}=0.18$ \tabularnewline
\end{tabular}
\end{ruledtabular}

\end{table}

Comparing Tables~\ref{tab:dimer_z} and \ref{tab:dimer_x} at the
same parameters ($k=1$, $h=0.5$, $\xi=0.1$, $\Phi\simeq1.33$),
we see that the parallel configuration runs systematically faster
than the normal one: the precession frequency is higher (2.46 GHz
vs.\ 2.32 GHz), $\omega_{n1}$ is slightly higher (4.97 GHz vs.\ 4.64
GHz), and $\omega_{n2}$ is markedly larger (0.18 GHz vs.\ 0.10 GHz); this is consistent
with the first-order scalings $(1+\Phi)\xi$ and $\Phi\xi$, Eqs.~\eqref{eq:omegan_dimer_x_DL}
and \eqref{eq:omegan_dimer_z_DL}: the extra direct contribution of
$\xi$ to $H_{0}$ appears only when the bond itself carries the field
and the anisotropy. The two configurations also differ in which mode
is stiffer: in the normal configuration the antisymmetric, dynamically
dominant mode $\omega_{-}$ is also the faster one, whereas in the
parallel configuration it is the non-excited symmetric mode $\omega_{+}$
that is faster, while $\omega_{-}$ remains the one setting $\omega_{n1}=2\omega_{-}$.

\subsection{Mixed configuration: field along $z$, anisotropy along $x$}

\label{sec:dimer_mixed} 
\begin{figure}[t]
\centering \includegraphics[width=1\columnwidth]{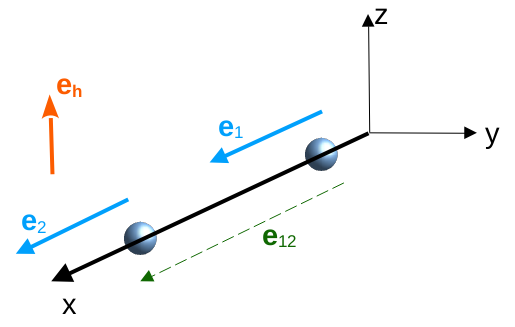}
\caption{Two nanomagnets separated by a center-to-center vector $\bm{e}_{12}$,
with easy axes along the dimer bond and normal to applied field.}
\label{fig:HorizDimer_mixed} 
\end{figure}

For $\bm{e}_{h}=\bm{e}_{z}$, $\bm{e}_{1}=\bm{e}_{2}=\bm{e}_{12}=\bm{e}_{x}$
{[}see Fig.~\ref{fig:HorizDimer_mixed}{]}, the equilibrium direction
$\mathbf{m}_{i}^{0}=(\sin\theta,0,\cos\theta)$ is no longer aligned
with either $h$ or $k$. Here $\mathbf{H}_{1}=\big(2km_{1x}+\xi(1+\Phi)m_{2x},\,-\xi m_{2y},\,2h-\xi\Phi m_{2z}\big)$.
The torque-balance condition $\mathbf{m}_{1}^{0}\times\mathbf{H}_{1}^{0}=0$
gives 
\begin{equation}
\cos\theta_{0}=\frac{2h}{H_{K}},\qquad H_{K}\equiv2k+\xi(1+2\Phi),\label{eq:theta0_mixed}
\end{equation}
in agreement with Ref.~\cite{francoetal14jap}, with
the field projected on the equilibrium direction $H_{0}\equiv2k+\xi(1+\Phi)$.

\begin{figure}[t]
\centering \includegraphics[width=0.48\textwidth]{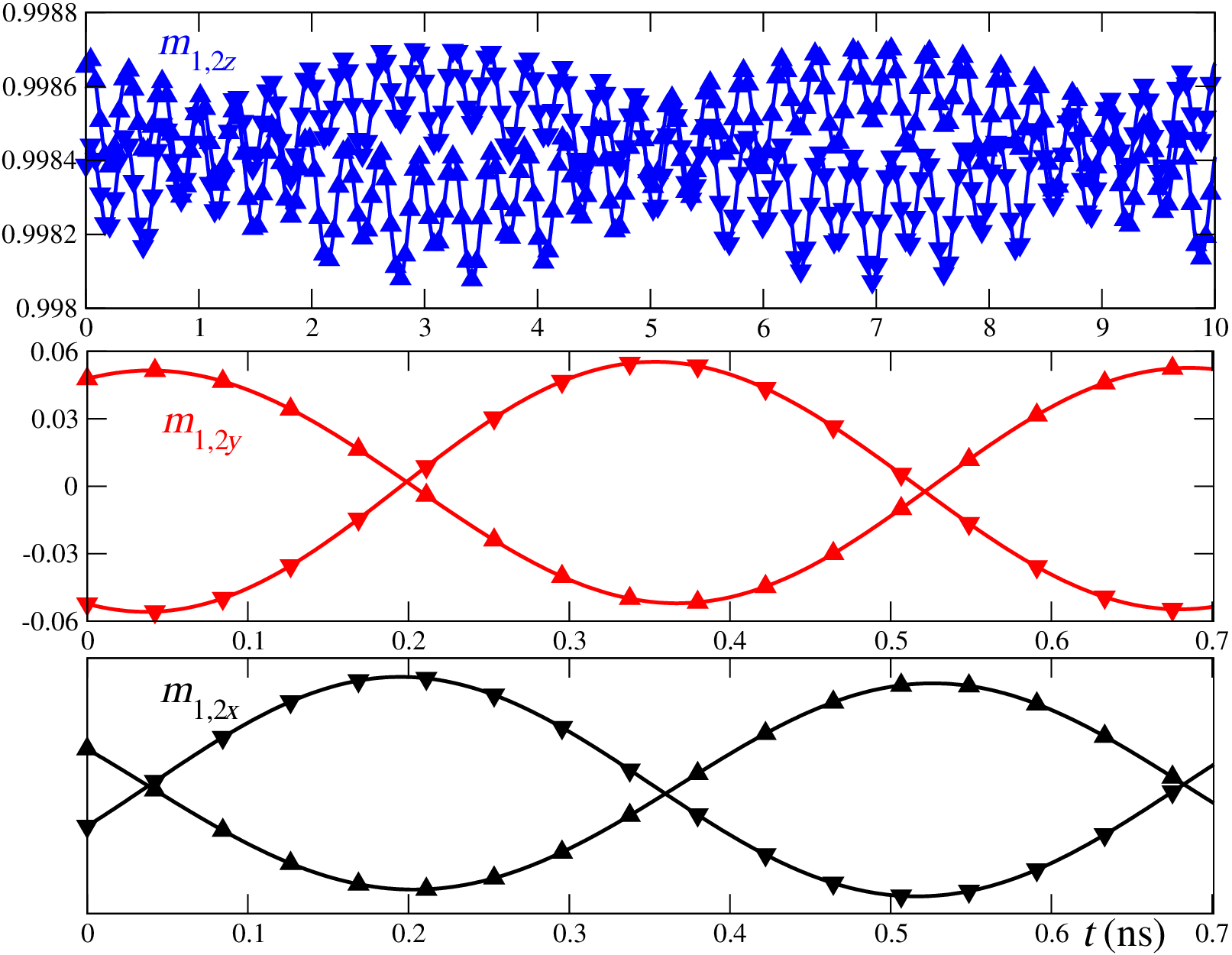}\hfill{}\includegraphics[width=0.48\textwidth]{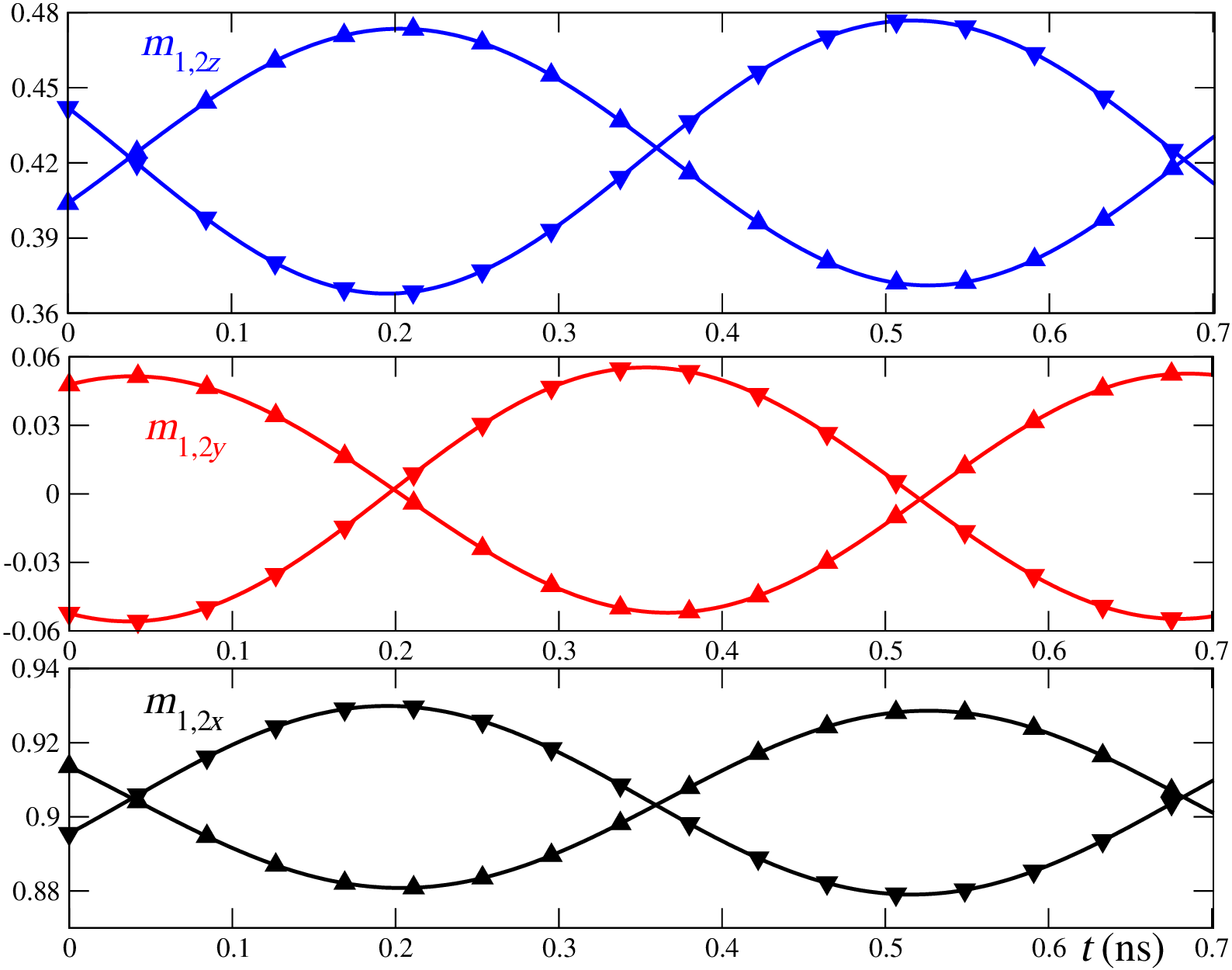}
\caption{Mixed configuration, $h=0.5$, $k=1$, $\xi=0.1$: numerical time
profiles of the two macrospins in the laboratory frame (left), where
only the precession mode is visible, and in the frame local to the
effective field direction (right), where both nutation frequencies
at $2\omega_{-}$ and $\omega_{+}-\omega_{-}$ become directly visible.}
\label{fig:MomentsXZ} 
\end{figure}

Rotating to the local frame $\bm{e}_{X}=\cos\theta\,\bm{e}_{x}-\sin\theta\,\bm{e}_{z}$,
$\bm{e}_{Y}=\bm{e}_{y}$, $\bm{e}_{Z}=\sin\theta\,\bm{e}_{x}+\cos\theta\,\bm{e}_{z}$,
writing $\mathbf{m}_{i}\simeq\bm{e}_{Z}+u_{i}\bm{e}_{X}+v_{i}\bm{e}_{Y}$,
and linearizing gives, for nanomagnet 1, 
\begin{align}
\dot{u}_{1} & =-\xi v_{2}-H_{0}v_{1},\nonumber \\
\dot{v}_{1} & =(H_{0}-2k\cos^{2}\theta)u_{1}-\xi\big(\cos^{2}\theta+\Phi\cos2\theta\big)u_{2},\label{eq:mixed_linearized}
\end{align}
and symmetrically for nanomagnet 2. {[}The coefficient of $u_{2}$
in $\dot{v}_{1}$ combines the shape-anisotropy and dipolar contributions
to the transverse stiffness with the correct $\cos2\theta$ weight
for the $\Phi$ term. This point is worth stating explicitly, since
it is easy to drop the $\cos2\theta$ factor by analogy with the simpler
configurations above; the two are equal only at $\theta=0$.{]} The
symmetric ($u^{+}=u_{1}+u_{2}$) and antisymmetric ($u^{-}=u_{1}-u_{2}$)
combinations decouple into harmonic oscillators of frequency $\omega_{\pm}^{2}=A^{\pm}B^{\pm}$,
with 
\begin{subequations}
\begin{align}
A^{+} & =H_{0}+\xi=2k+\xi(2+\Phi),\nonumber \\
B^{+} & =(2k+\xi(1+2\Phi))\sin^{2}\theta=\frac{H_{K}^{2}-4h^{2}}{H_{K}},
\end{align}
giving 
\begin{equation}
\omega_{+}=\frac{1}{\sqrt{H_{K}}}\sqrt{(H_{K}^{2}-4h^{2})\big(2k+\xi(2+\Phi)\big)},\label{eq:omegap_mixed}
\end{equation}
in agreement with Ref.~\cite{francoetal14jap}, and
\begin{align}
A^{-} & =H_{0}-\xi=2k+\xi\Phi,\nonumber \\
B^{-} & =\frac{H_{K}^{2}(2k+\xi)-4h^{2}\big(2k-\xi(1+2\Phi)\big)}{H_{K}^{2}},
\end{align}
giving 
\begin{align}
\omega_{-} & =\frac{1}{H_{K}}\sqrt{\Big[H_{K}^{2}(2k+\xi)-4h^{2}\big(2k-\xi(1+2\Phi)\big)\Big]}\nonumber \\
 & \quad\times\sqrt{\big(2k+\xi\Phi\big)},\label{eq:omegam_mixed}
\end{align}
\end{subequations}
 in agreement with Ref.~\cite{francoetal14jap}. In the saturated
regime $2h>H_{K}$ ($\theta_{0}=0$), $H_{0}=2h-\xi\Phi$ and 
\begin{equation}
\omega_{\mathrm{sat}}=\omega_{+}=\sqrt{\big(2h-2k-\xi(1+2\Phi)\big)\big(2h+\xi(1-\Phi)\big)}.\label{eq:omega_sat}
\end{equation}
As in the previous sections, the corresponding nutation frequencies
are obtained numerically in the frame local to the effective field
direction, in which the precession mode is filtered out and both nutation
frequencies become directly visible: $\omega_{n1}=2\omega_{-}$ as
before, but here $\omega_{n2}=\omega_{+}-\omega_{-}$ (the easy axis
lies along the bond, as in Sec.~\ref{sec:dimer_x}, so $\omega_{+}>\omega_{-}$
rather than $\omega_{-}>\omega_{+}$ as in Sec.~\ref{sec:dimer_z}).
Fig.~\ref{fig:MomentsXZ} shows the corresponding numerical time profiles:
only the precession mode is visible in the laboratory frame, while
both nutation frequencies, $2\omega_{-}$ and $\omega_{+}-\omega_{-}$,
appear once transformed to the frame local to the effective field.

Let us summarize by collecting the results of Secs.~\ref{sec:dimer_z}--\ref{sec:dimer_mixed}
at the same parameters ($k=1$, $h=0.5$, $\xi=0.1$, $\Phi\simeq1.33$)
and discuss their ranking. The parallel configuration gives the highest
frequencies throughout (precession $2.46$ GHz, $f_{n1}=4.97$
GHz, $f_{n2}=0.18$ GHz); the normal configuration gives the lowest
$f_{n2}$ ($0.11$ GHz) but not the lowest precession frequency (2.32
GHz); and the mixed configuration gives an intermediate $f_{n2}\simeq0.13$
GHz together with the lowest precession frequency and $f_{n1}$ of
the three ($1.55$ GHz and $3.17$ GHz respectively, with $\cos\theta_{0}=2h/H_{K}\simeq0.42$,
i.e.\ $\theta_{0}\simeq65^{\circ}$). This overall slowing-down of
the mixed configuration is a zeroth-order geometric effect, independent
of $\xi$ and $\Phi$: since the field and the anisotropy axis are
no longer collinear, the equilibrium tilts away from both, which reduces
the net restoring stiffness relative to the two collinear configurations.

The common-mode fields of the normal and parallel configurations,
$H_{0}^{\perp}=2h+2k-\xi\Phi$ (Sec.~\ref{sec:dimer_z}) and $H_{0}^{\parallel}=2h+2k+\xi(1+\Phi)$
(Sec.~\ref{sec:dimer_x}), satisfy $H_{0}^{\parallel}-H_{0}^{\perp}=\xi(1+2\Phi)>0$
for any $\xi>0$ and $\Phi>-1/2$. Therefore, the parallel configuration's
edge in precession frequency over the normal one is guaranteed by
sign alone, for any coupling strength or shape factor. We have further
checked numerically that the complete ranking, \textit{i.e.} parallel
configuration being highest in precession, $\omega_{n1}$, and $\omega_{n2}$,
holds over several hundreds of grid points spanning the realistic
weak-coupling regime $\xi\le h$, $h\in[0.2,1.5]\,k$, $\Phi\in[1,2]$.
For an experimentalist aiming to maximize $\omega_{n2}$, and thus
resolve it more easily from the precession and $\omega_{n1}$ signals,
the parallel configuration is therefore the configuration of choice:
it alone combines the full point-dipole-level geometric contribution
to $H_{0}$ with the shape correction $\Phi$, Eq.~\eqref{eq:omegan_dimer_x_DL}.

A final remark is in order here. These same numbers make the case,
from a purely theoretical standpoint, for retaining the shape-dependent
coupling $\Phi$ rather than reverting to the point-dipole approximation
$\Phi\to1$. Even for the comparatively well-separated FeV disks taken
as our reference example ($\varsigma=d/L\simeq30$), $\Phi\simeq1.33$
already departs from the point-dipole value, which is enough to visibly
shift $\omega_{n2}$ and $H_{0}$ in every configuration above. Since
$\Phi(\varsigma,\tau)\to1$ only in the $\varsigma\to\infty$ limit,
this correction grows as the dimer is packed more tightly, i.e.\ at
the higher concentrations relevant to real nanomagnet assemblies;
neglecting $\Phi$ is therefore least justified precisely in the regime
where closely-spaced dimers matter most.

\subsection{Surface (fourth-order) anisotropy}

\label{sec:dimer_k4}

Finally, we superimpose on the dipolar-coupled dimer the shape-induced
surface anisotropy of Secs.~\ref{sec:oblate}-\ref{sec:cylinder},
using the same $4k_{4}$ convention throughout for consistency: 
\begin{align}
\mathbf{h}_{\mathrm{eff},1}={} & 2h\bm{e}_{h}+2k(\mathbf{m}_{1}\cdot\bm{e}_{1})\bm{e}_{1}\nonumber \\
 & -\xi\big[\mathbf{J}\mathbf{m}_{2}-3\psi(\mathbf{m}_{2}\cdot\bm{e}_{x})\bm{e}_{x}\big]\nonumber \\
 & -4k_{4}\big[(\mathbf{m}_{1}\cdot\bm{e}_{x})^{3}\bm{e}_{x}+(\mathbf{m}_{1}\cdot\bm{e}_{y})^{3}\bm{e}_{y}+(\mathbf{m}_{1}\cdot\bm{e}_{z})^{3}\bm{e}_{z}\big]\nonumber \\
 & -4k_{4}\delta\big[(\mathbf{m}_{1}\cdot\bm{e}_{x})^{2}(\mathbf{m}_{1}\cdot\bm{e}_{y})\bm{e}_{y}\nonumber \\
 & \quad+(\mathbf{m}_{1}\cdot\bm{e}_{y})^{2}(\mathbf{m}_{1}\cdot\bm{e}_{x})\bm{e}_{x}\big]\nonumber \\
 & +\Big(\frac{2k_{s}}{N_{z}}-D_{z}\Big)(\mathbf{m}_{1}\cdot\bm{e}_{z})\bm{e}_{z}\nonumber \\
 & +\Big(2k_{s}\frac{N_{y}N_{z}}{\mathcal{N}}-D_{y}\Big)(\mathbf{m}_{1}\cdot\bm{e}_{y})\bm{e}_{y}\nonumber \\
 & +\Big(2k_{s}\frac{N_{x}N_{z}}{\mathcal{N}}-D_{x}\Big)(\mathbf{m}_{1}\cdot\bm{e}_{x})\bm{e}_{x},
\end{align}
and symmetrically for nanomagnet 2. No closed-form frequencies are
derived for this combined case; we restrict ourselves to a direct
numerical comparison of the resulting $\mathbf{m}(t)$ profiles with
the MSP result, both in the laboratory frame and in the frame local
to the effective field, for $k_{s}=0.01$, $k_{c}=0.001$, $h^{z}=0.1$,
$k_{2}=0.000665$, $k_{4}=0.8\,k_{s}^{2}/6=1.33\times10^{-5}$, $\delta=0.6$,
$N_{x}=N_{y}=25$, $N_{z}=9$ ($\mathcal{N}=3969$, of which $N_{c}=2639$
core spins).
The two macrospins precess in antiphase throughout, which is consistent with the antisymmetric normal mode dominating the dynamics
for this initial condition: as seen above, in the laboratory frame the components $m_{1i}(t)$, $m_{2i}(t)$ ($i=x,y,z$) display only this common precession, while transforming to the frame local to the effective field of each nanomagnet isolates the nutation superimposed on it.

\begin{figure}[t]
\centering\includegraphics[width=0.48\textwidth]{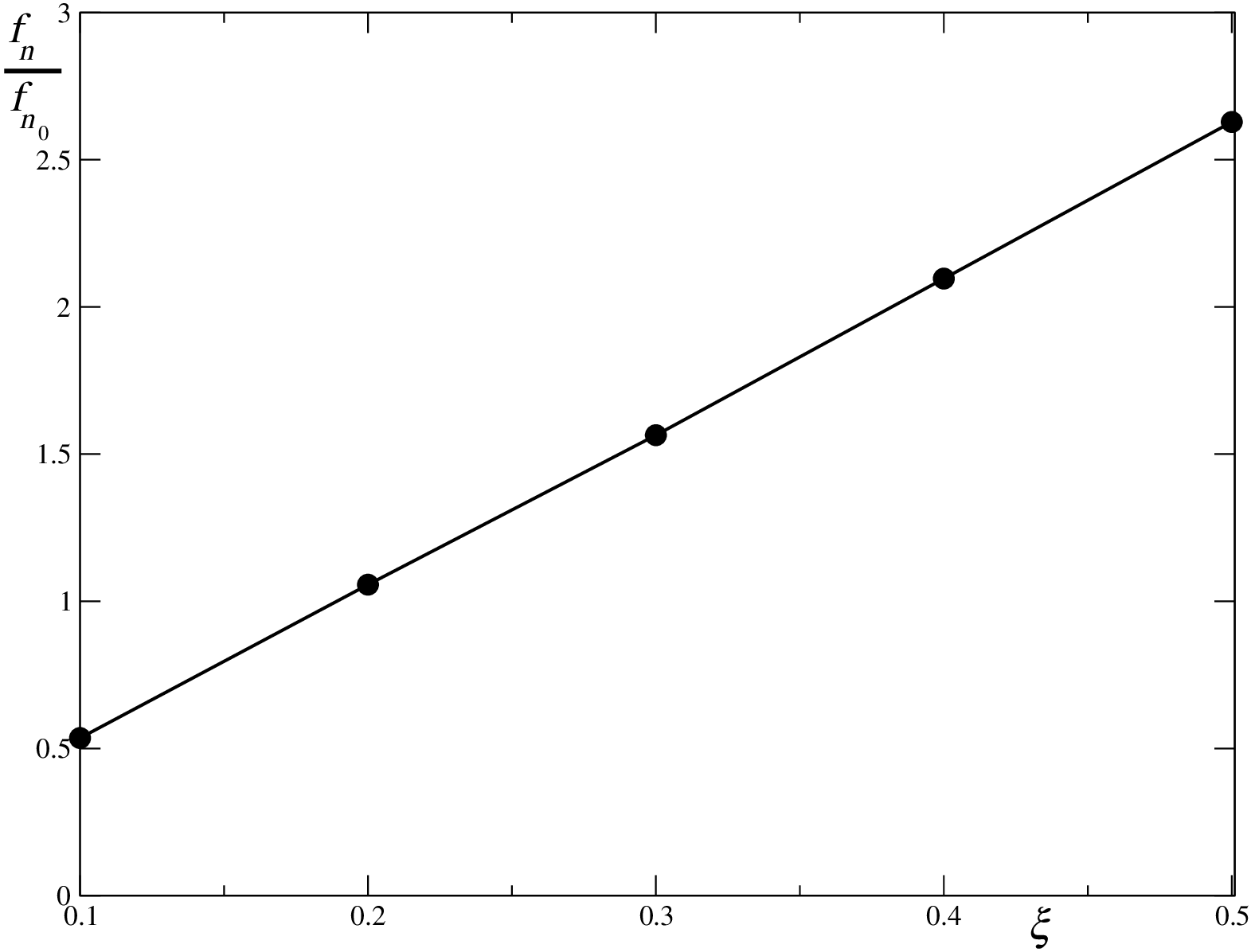} \caption{Nutation frequency $f_{n}$, normalized by its uncoupled ($\xi=0$)
value $\omega_{n0}$, vs.\ dipolar coupling strength $\xi$, for
the dimer model of Sec.~\ref{sec:dimer_k4} realigned to the cylinder
geometry of Fig.~\ref{fig:Oblate_hz_cylinder}. The precession ratio
$f_{p}/f_{p0}$ is identical, since $f_{n0}=2f_{p0}$,
and is omitted.}
\label{fig:Omega_ratio} 
\end{figure}

As a check that this combined model reduces, in the uncoupled limit,
to the isolated-cylinder results of Sec.~\ref{sec:cylinder}, we
repeated the calculation above with the easy axis and dipolar geometry
realigned to the cylinder case ($\bm{e}_{1}=\bm{e}_{2}=\bm{e}_{z}$,
$k_{c}=-0.001<0$, same $\eta_{x},\eta_{z},k_{s},k_{4},\delta$ as
in Fig.~\ref{fig:Oblate_hz_cylinder}), and with the Zeeman term
of Eq.~\eqref{eq:E_dimer} taken as $h$ rather than $2h$, \textit{i.e.},
renormalizing the dimer's field convention back to that of the single-nanomagnet
model, Eq.~\eqref{eq:b_EOSP}.
With $\xi=0$ this exactly reproduces
the equilibrium and precession/nutation frequencies $f_{p0},f_{n0}$
of Fig.~\ref{fig:Oblate_hz_cylinder} ($f_{p0}\simeq9.9\,\mathrm{GHz}$
and $f_{n0}\simeq19.7\,\mathrm{GHz}$ in physical units). Fig.~\ref{fig:Omega_ratio}
then shows, for $\xi\in[0.1,0.5]$, the nutation frequency $\omega_{n}$
normalized by its uncoupled value $\omega_{n0}$, plotted against
the dipolar coupling strength $\xi$; since the uncoupled frequencies
$\omega_{p0},\omega_{n0}$ are of the order of the GHz whereas the
coupled frequencies $\omega_{p},\omega_{n}$ are of the order of the
THz, plotting the raw frequencies is uninformative and the normalized
ratio is used instead. Since $\omega_{n0}=2\omega_{p0}$, the precession
ratio $\omega_{p}/\omega_{p0}$ coincides exactly with $\omega_{n}/\omega_{n0}$
and so carries no additional information; we therefore omit it and
show only the nutation panel. Over the full range, $\omega_{n}/\omega_{n0}$
grows linearly in $\xi$, with no visible curvature, which is consistent with
a leading-order dipolar correction.

\section{Conclusion}

\label{sec:conclusion}

Nutation can arise from several distinct microscopic mechanisms. Building
on the general picture established in a companion work~\cite{KacThi_prb2026},
that whenever fast fluctuations are dynamically coupled to a slow
collective mode, their adiabatic elimination generically dresses the
slow mode's precession with a wobble on top of it, we show here that
one such origin, realized concretely for an isolated nanomagnet, is
the spin misalignment induced by the quartic, cubic-symmetry surface
anisotropy generated by broken exchange bonds at the boundary of a
simple-cubic lattice: once renormalized into an effective one-spin
energy, this misalignment produces nutation without invoking any phenomenological
inertial term. This mechanism gives closed-form precession and nutation
frequencies for prolate and oblate parallelepipeds, validated against
the full atomistic Landau-Lifshitz dynamics; for cylinders, the same
renormalization is only partially tractable analytically, and we used
a working approximation, validated numerically, leaving the exact
cylindrical boundary-value problem for dedicated future treatment.

Extending this framework to two dipolar-coupled nanomagnets, accounting
for both their anisotropy and the finite-size shape correction $\Phi$
to the point-dipole approximation, we obtain the symmetric- and antisymmetric-mode
frequencies in the normal, parallel, and mixed configurations. Comparing
the three at common parameters gives a clear, directly testable prediction:
the parallel configuration, with both the field and easy axes along
the dimer bond, yields the highest precession and nutation frequencies
of the three, and is therefore the configuration of choice for resolving
the nutation mode experimentally. We further find that this ranking,
and the nutation frequency itself, depend on $\Phi$ in a way the
point-dipole approximation ($\Phi\to1$) cannot capture once nanomagnets
are packed closely enough for realistic assembly concentrations: retaining
the shape-dependent dipolar coupling is a practical necessity in that
regime, not merely a formal refinement.

Nutation has, to date, been measured only in continuous ferromagnetic
thin films. The frequencies and configuration dependence derived here
for a dipolar-coupled dimer, which is the elementary building block
of a nanomagnet assembly, provide quantitative, shape- and interaction-specific
predictions against which such a measurement could be directly compared,
and we hope they will motivate the corresponding experiment.

\bibliographystyle{apsrev4-1} 

\begin{thebibliography}{{\citenamefont {Naletov}\ \emph {et~al.}(2011)\citenamefont   {Naletov}, \citenamefont {de~Loubens}, \citenamefont {Albuquerque},   \citenamefont {Borlenghi}, \citenamefont {Cros}, \citenamefont {Faini},   \citenamefont {Grollier},\ and\ \citenamefont   {Hurdequint}}}
\bibitem[{\citenamefont {Ciornei}\ \emph {et~al.}(2011)\citenamefont   {Ciornei}, \citenamefont {Rub{\'\i}},\ and\ \citenamefont   {Wegrowe}}]{Ciornei_PhysRevB2011}\BibitemOpen
\bibfield {author} {\bibinfo {author} {\bibfnamefont{M.-C.}\ \bibnamefont{Ciornei}},
\bibinfo {author} {\bibfnamefont{J.~M.}\ \bibnamefont{Rub{í}}},
\ and\ \bibinfo {author} {\bibfnamefont{J.-E.}\ \bibnamefont{Wegrowe}},\ }\bibfield
{title} {\enquote{\bibinfo {title} {{Magnetization dynamics
in the inertial regime: Nutation predicted at short time scales}},}\
 }\href{http://\%5C\%5Cdoibase\%5C\%2010.1103/PhysRevB.83.020410}{\bibfield  {journal} {\bibinfo   {journal} {Phys. Rev. B}\ }\textbf {\bibinfo {volume} {83}},\ \bibinfo   {pages} {020410} (\bibinfo {year} {2011})}\BibitemShut{NoStop}%
\bibitem[{\citenamefont {Olive}\ \emph {et~al.}(2012)\citenamefont {Olive},   \citenamefont {Lansac},\ and\ \citenamefont {Wegrowe}}]{Olive_JAP_2012}\BibitemOpen
\bibfield {author} {\bibinfo {author} {\bibfnamefont{E.}~\bibnamefont{Olive}},
\bibinfo {author} {\bibfnamefont{Y.}~\bibnamefont{Lansac}},
\
 and\ \bibinfo {author} {\bibfnamefont{J.-E.}\ \bibnamefont{Wegrowe}},\
 }\bibfield {title} {\enquote{\bibinfo {title} {{Beyond
ferromagnetic resonance: The inertial regime of the magnetization}},}\ }\href@noop
{} {\bibfield {journal} {\bibinfo {journal} {Applied Physics
Letters}\
 }\textbf{\bibinfo {volume} {100}},\ \bibinfo {pages} {192407}
(\bibinfo {year} {2012})}\BibitemShut{NoStop}%
\bibitem[{\citenamefont {Bhattacharjee}\ \emph {et~al.}(2012)\citenamefont   {Bhattacharjee}, \citenamefont {Nordstr{"o}m},\ and\ \citenamefont   {Fransson}}]{Bhattacharjee_PhysRevLett2012}\BibitemOpen
\bibfield {author} {\bibinfo {author} {\bibfnamefont{S.}~\bibnamefont{Bhattacharjee}},
\bibinfo {author} {\bibfnamefont{L.}~\bibnamefont{Nordstr{ö}m}},
\ and\ \bibinfo {author} {\bibfnamefont{J.}~\bibnamefont{Fransson}},\ }\bibfield
{title} {\enquote{\bibinfo {title} {{Atomistic Spin Dynamic
Method with both Damping and Moment of Inertia Effects Included from
First Principles}},}\ }\href@noop {} {\bibfield
{journal} {\bibinfo {journal} {Phys. Rev. Lett.}\ }\textbf{\bibinfo
{volume} {108}},\ \bibinfo {pages} {057204} (\bibinfo {year}
{2012})}\BibitemShut{NoStop}%
\bibitem[{\citenamefont {F{"a}hnle}\ \emph {et~al.}(2011)\citenamefont   {F{"a}hnle}, \citenamefont {Steiauf},\ and\ \citenamefont   {Illg}}]{Fahnle_PhysRevB2011}\BibitemOpen
\bibfield {author} {\bibinfo {author} {\bibfnamefont{M.}~\bibnamefont{F{ä}hnle}},
\bibinfo {author} {\bibfnamefont{D.}~\bibnamefont{Steiauf}},
\ and\ \bibinfo {author} {\bibfnamefont{C.}~\bibnamefont{Illg}},\
 }\bibfield {title} {\enquote{\bibinfo {title} {{Generalized
Gilbert equation including inertial damping: Derivation from an extended
breathing Fermi surface model}},}\ }\href{http://\%5C\%5Cdoibase\%5C\%2010.1103/PhysRevB.84.172403}{\bibfield  {journal} {\bibinfo  {journal} {Phys. Rev. B}\ }\textbf {\bibinfo   {volume} {84}},\ \bibinfo {pages} {172403} (\bibinfo {year}   {2011})}\BibitemShut{NoStop}%
\bibitem[{\citenamefont {Li}\ \emph {et~al.}(2015)\citenamefont {Li},   \citenamefont {Barra}, \citenamefont {Auffret}, \citenamefont {Ebels},\ and\   \citenamefont {Bailey}}]{LiEtAl_prb15}\BibitemOpen
\bibfield {author} {\bibinfo {author} {\bibfnamefont{Y.}~\bibnamefont{Li}},
\bibinfo {author} {\bibfnamefont{A.-L.}\ \bibnamefont{Barra}},
\bibinfo {author} {\bibfnamefont{S.}~\bibnamefont{Auffret}},
\bibinfo {author} {\bibfnamefont{U.}~\bibnamefont{Ebels}},
\ and\ \bibinfo {author} {\bibfnamefont{W.~E.}\ \bibnamefont{Bailey}},\ }\bibfield
{title} {\enquote{\bibinfo {title} {{Inertial terms to magnetization
dynamics in ferromagnetic thin films}},}\ }\href@noop
{} {\bibfield {journal} {\bibinfo {journal} {Phys. Rev.
B}\ }\textbf{\bibinfo {volume} {92}},\ \bibinfo {pages}
{140413} (\bibinfo {year} {2015})}\BibitemShut{NoStop}%
\bibitem[{\citenamefont {Mondal}\ \emph {et~al.}(2017)\citenamefont {Mondal},   \citenamefont {Berritta}, \citenamefont {Nandy},\ and\ \citenamefont   {Oppeneer}}]{MondalEtal_PhysRevB2017}\BibitemOpen
\bibfield {author} {\bibinfo {author} {\bibfnamefont{R.}~\bibnamefont{Mondal}},
\bibinfo {author} {\bibfnamefont{M.}~\bibnamefont{Berritta}},
\bibinfo {author} {\bibfnamefont{A.~K.}\ \bibnamefont{Nandy}},
\ and\
 \bibinfo {author} {\bibfnamefont{P.~M.}\ \bibnamefont{Oppeneer}},\
 }\bibfield {title} {\enquote{\bibinfo {title} {{Relativistic
theory of magnetic inertia in ultrafast spin dynamics}},}\ }\href{http://\%5C\%5Cdoibase\%5C\%20\%5C\%20\%5C\%2010.1103/PhysRevB.96.024425}{\bibfield  {journal} {\bibinfo  {journal} {Phys.   Rev. B}\ }\textbf {\bibinfo {volume} {96}},\ \bibinfo {pages} {024425}   (\bibinfo {year} {2017})}\BibitemShut{NoStop}%
\bibitem[{\citenamefont {{P. Thibaudeau, S. Nicolis}}(2021)}]{ThiNico_epjb21}\BibitemOpen
\bibfield {author} {\bibinfo {author} {\bibnamefont{{P.
Thibaudeau, S. Nicolis}}},\ }\bibfield {title} {\enquote{\bibinfo
{title} {{Emerging magnetic nutation}},}\ }\href@noop
{} {\bibfield {journal} {\bibinfo {journal} {{Eur. Phys.
J. B}}\ }\textbf{\bibinfo {volume} {94}},\ \bibinfo {pages}
{196} (\bibinfo {year} {2021})}\BibitemShut{NoStop}%
\bibitem[{\citenamefont {Neeraj}\ \emph {et~al.}(2021)\citenamefont {Neeraj}   \emph {et~al.}}]{NeerajEtAl_nat21}\BibitemOpen
\bibfield {author} {\bibinfo {author} {\bibfnamefont{K.}~\bibnamefont{Neeraj}}
\emph{et~al.},\ }\bibfield {title} {\enquote{\bibinfo {title}
{{Inertial spin dynamics in ferromagnets}},}\ }\href@noop
{} {\bibfield {journal} {\bibinfo {journal} {Nature Phys.}\ }\textbf{\bibinfo
{volume} {17}},\ \bibinfo {pages} {245} (\bibinfo {year}
{2021})}\BibitemShut{NoStop}%
\bibitem[{\citenamefont {Unikandanunni}\ \emph {et~al.}(2022)\citenamefont   {Unikandanunni} \emph {et~al.}}]{Unikandanunni_prl22}\BibitemOpen
\bibfield {author} {\bibinfo {author} {\bibfnamefont{U.}~\bibnamefont{Unikandanunni}}
\emph{et~al.},\ }\bibfield {title} {\enquote{\bibinfo {title}
{{Inertial spin dynamics in epitaxial cobalt films}},}\ }\href@noop
{} {\bibfield {journal} {\bibinfo {journal} {Phys. Rev.
Lett.}\ } {\bibinfo {volume} {129}},\ \bibinfo {pages}
{237201} (\bibinfo {year} {2022})}\BibitemShut{NoStop}%
\bibitem[{\citenamefont {{A. De, J. Schlegel, A. Lentfert, L. Scheuer, B.   Stadtm{"u}ller, Ph. Pirro, G. von Freymann, U. Nowak, and M   Aeschlimann}}(2025)}]{DeEtAl_arxiv24}\BibitemOpen
\bibfield {author} {\bibinfo {author} {\bibnamefont{{A.
De, J. Schlegel, A. Lentfert, L. Scheuer, B. Stadtm{ü}ller, Ph.
Pirro, G. von Freymann, U. Nowak, and M Aeschlimann}}},\ }\bibfield
{title} {\enquote{\bibinfo {title} {Magnetic nutation: Transient
separation of magnetization from its angular momentum},}\ }\href{http://\%5C\%5Cdoibase\%5C\%2010.1103/PhysRevB.111.014432}{\bibfield   {journal} {\bibinfo  {journal} {Phys. Rev. B}\ }\textbf {\bibinfo {volume}   {111}},\ \bibinfo {pages} {014432} (\bibinfo {year} {2025})},\ \Eprint
{http://arxiv.org/abs/2405.01334} {arXiv:2405.01334} \BibitemShut{NoStop}%
\bibitem[{\citenamefont {Bastardis}\ \emph {et~al.}(2018)\citenamefont   {Bastardis}, \citenamefont {Vernay},\ and\ \citenamefont   {Kachkachi}}]{bastardis18prb}\BibitemOpen
\bibfield {author} {\bibinfo {author} {\bibfnamefont{R.}~\bibnamefont{Bastardis}},
\bibinfo {author} {\bibfnamefont{F.}~\bibnamefont{Vernay}},
\
 and\ \bibinfo {author} {\bibfnamefont{H.}~\bibnamefont{Kachkachi}},\
 }\bibfield {title} {\enquote{\bibinfo {title} {Magnetization
nutation induced by surface effects in nanomagnets},}\ }\href{http://\%5C\%5Cdoibase\%5C\%20\%5C\%20\%5C\%2010.1103/physrevb.98.165444}{\bibfield  {journal} {\bibinfo  {journal}   {Physical Review B}\ }\textbf {\bibinfo {volume} {98}},\ \bibinfo {pages}   {165444} (\bibinfo {year} {2018})}\BibitemShut{NoStop}%
\bibitem[{\citenamefont {{M. Adams, R. Bastardis, A. Michels, and H.   Kachkachi}}(2024)}]{AdamsEtAl_prb24_110}\BibitemOpen
\bibfield {author} {\bibinfo {author} {\bibnamefont{{M. Adams, R. Bastardis, A. Michels, and H. Kachkachi}}},\ }\bibfield
{title} {\enquote{\bibinfo {title} {{Low-frequency signature of magnetization nutation in nanomagnets}},}\ }\href@noop
{} {\bibfield {journal} {\bibinfo {journal} {{Phys. Rev. B}}\ }\textbf{\bibinfo {volume} {110}},\ \bibinfo {pages}
{054415} (\bibinfo {year} {2024})}\BibitemShut{NoStop}%
\bibitem[{\citenamefont {Kachkachi}\ and\ \citenamefont   {Thibaudeau}(2026)}]{KacThi_prb2026}\BibitemOpen
\bibfield {author} {\bibinfo {author} {\bibfnamefont{H.}~\bibnamefont{Kachkachi}}\ and\ \bibinfo
{author} {\bibfnamefont{P.}~\bibnamefont{Thibaudeau}},\ }\bibfield
{title} {\enquote{\bibinfo {title} {Extended {Landau}-{Lifshitz}
equation for nanomagnets: Path-integral derivation of surface-induced
magnetization nutation},}\ }\href{http://\%5C\%5Cdoibase\%5C\%20\%5C\%20\%5C\%2010.1103/sqgp-lmm1}{\bibfield  {journal} {\bibinfo  {journal} {Phys. Rev. B}\   }\textbf {\bibinfo {volume} {114}},\ \bibinfo {pages} {214413} (\bibinfo   {year} {2026})}\BibitemShut{NoStop}%
\bibitem[{\citenamefont {{A. F. Franco, J. L. D{\'e}jardin, and H.   Kachkachi}}(2014)}]{francoetal14jap}\BibitemOpen
\bibfield {author} {\bibinfo {author} {\bibnamefont{{A.
F. Franco, J. L. D{é}jardin, and H. Kachkachi}}},\ }\bibfield
{title} {\enquote{\bibinfo {title} {Ferromagnetic resonance
of a magnetic dimer with dipolar coupling},}\ }\href{http://\%5C\%5Cdoibase\%5C\%2010.1063/1.4904750}{\bibfield  {journal}   {\bibinfo  {journal} {{J. Appl. Phys.}}\ }\textbf {\bibinfo {volume} {116}},\   \bibinfo {pages} {243905} (\bibinfo {year} {2014})},\ \Eprint
{http://arxiv.org/abs/1408.1594} {arXiv:1408.1594} \BibitemShut{NoStop}%
\bibitem[{\citenamefont {Garanin}\ and\ \citenamefont   {Kachkachi}(2003)}]{garkac03prl}\BibitemOpen
\bibfield {author} {\bibinfo {author} {\bibfnamefont{D.~A.}\ \bibnamefont{Garanin}}\ and\ \bibinfo
{author} {\bibfnamefont{H.}~\bibnamefont{Kachkachi}},\ }\bibfield
{title} {\enquote{\bibinfo {title} {{Surface Contribution
to the Anisotropy of Magnetic Nanoparticles}},}\ }\href{http://\%5C\%5Cdoibase\%5C\%2010.1103/PhysRevLett.90.065504}{\bibfield  {journal} {\bibinfo   {journal} {Phys. Rev. Lett.}\ }\textbf {\bibinfo {volume} {90}},\ \bibinfo   {pages} {065504} (\bibinfo {year} {2003})}\BibitemShut{NoStop}%
\bibitem[{\citenamefont {{H. Kachkachi}}(2007)}]{kachkachi07j3m}\BibitemOpen
\bibfield {author} {\bibinfo {author} {\bibnamefont{{H.
Kachkachi}}},\
 }\bibfield {title} {\enquote{\bibinfo {title} {Effects
of spin non-collinearities in magnetic nanoparticles},}\ }\href@noop
{} {\bibfield {journal} {\bibinfo {journal} {{J. Magn.
Magn. Mater.}}\ }\textbf{\bibinfo {volume} {316}},\ \bibinfo
{pages} {248} (\bibinfo {year} {2007})}\BibitemShut{NoStop}%
\bibitem[{\citenamefont {{R. Yanes, O. Fesenko-Chubykalo, H. Kachkachi, D. A.   Garanin, R. Evans, R. W. Chantrell}}(2007)}]{yanesetal07prb}\BibitemOpen
\bibfield {author} {\bibinfo {author} {\bibnamefont{{R.
Yanes, O. Fesenko-Chubykalo, H. Kachkachi, D. A. Garanin, R. Evans,
R. W. Chantrell}}},\ }\bibfield {title} {\enquote{\bibinfo
{title} {{Effective anisotropies and energy barriers of magnetic
nanoparticles within the N{é}el's surface anisotropy}},}\ }\href@noop
{} {\bibfield {journal} {\bibinfo {journal} {{Phys. Rev.
B}}\ }\textbf{\bibinfo {volume} {76}},\
 \bibinfo {pages} {064416} (\bibinfo {year} {2007})}\BibitemShut{NoStop}%
\bibitem[{\citenamefont {{M. P. Adams, A. Michels and H.   Kachkachi}}(2023)}]{AdamsEtal_ps23}\BibitemOpen
\bibfield {author} {\bibinfo {author} {\bibnamefont{{M.
P. Adams, A. Michels and H. Kachkachi}}},\ }\bibfield {title}
{\enquote{\bibinfo {title} {Spatial magnetization profile in
spherical nanomagnets with surface anisotropy: Green's function approach},}\ }\href@noop
{} {\bibfield {journal} {\bibinfo {journal} {Phys. Scr.}\ }\textbf{\bibinfo
{volume} {98}},\ \bibinfo {pages} {105512} (\bibinfo {year}
{2023})}\BibitemShut{NoStop}%
\bibitem[{\citenamefont {Wysin}(2012)}]{Wysin}\BibitemOpen \bibfield
{author} {\bibinfo {author} {\bibfnamefont{G.~M.}\ \bibnamefont{Wysin}},\ }\href@noop
{} {\enquote{\bibinfo {title} {Demagnetization fields},}\ }\bibinfo
{howpublished} {Lecture notes, Kansas State University} (\bibinfo
{year} {2012}),\ \bibinfo {note} {cylinder: Eqs.~(2.8)--(2.9);
square prism, effective-radius approximation: Eq.~(3.50). \url{https://www.phys.ksu.edu/personal/wysin/notes/demag.pdf}}\BibitemShut{NoStop}%
\bibitem[{\citenamefont {{M. Jamet, W. Wernsdorfer, C. Thirion, D. Mailly, V.   Dupuis, P. M{\'e}linon, and A. P{\'e}rez}}(2001)}]{jametetal01prl}\BibitemOpen
\bibfield {author} {\bibinfo {author} {\bibnamefont{{M.
Jamet, W. Wernsdorfer, C. Thirion, D. Mailly, V. Dupuis, P. M{é}linon,
and A. P{é}rez}}},\ }\bibfield {title} {\enquote{\bibinfo
{title} {{Magnetic anisotropy of a single cobalt nanocluster}},}\ }\href@noop
{} {\bibfield {journal} {\bibinfo {journal} {{Phys. Rev.
Lett.}}\ }\textbf{\bibinfo {volume} {86}},\ \bibinfo {pages}
{4676} (\bibinfo {year} {2001})}\BibitemShut{NoStop}%
\bibitem[{\citenamefont {{M. Jamet, W. Wernsdorfer, C. Thirion, V. Dupuis, P.   M{\'e}linon, A. P{\'e}rez, and D. Mailly}}(2004)}]{jametetal04prb}\BibitemOpen
\bibfield {author} {\bibinfo {author} {\bibnamefont{{M.
Jamet, W. Wernsdorfer, C. Thirion, V. Dupuis, P. M{é}linon, A. P{é}rez,
and D. Mailly}}},\ }\bibfield {title} {\enquote{\bibinfo
{title} {{Magnetic anisotropy in single clusters}},}\ }\href@noop
{} {\bibfield {journal} {\bibinfo {journal} {{Phys. Rev.
B}}\ }\textbf{\bibinfo {volume} {69}},\
 \bibinfo {pages} {24401} (\bibinfo {year} {2004})}\BibitemShut{NoStop}%
\bibitem[{\citenamefont {Garanin}(2018)}]{Garanin_PhysRevB.98.054427}\BibitemOpen
\bibfield {author} {\bibinfo {author} {\bibfnamefont{D.~A.}\ \bibnamefont{Garanin}},\ }\bibfield
{title} {\enquote{\bibinfo {title} {{Effective anisotropy
due to the surface of magnetic nanoparticles}},}\ }\href{http://\%5C\%5Cdoibase\%5C\%20\%5C\%20\%5C\%2010.1103/PhysRevB.98.054427}{\bibfield  {journal} {\bibinfo  {journal} {Phys.   Rev. B}\ }\textbf {\bibinfo {volume} {98}},\ \bibinfo {pages} {054427}   (\bibinfo {year} {2018})},\ \Eprint
{http://arxiv.org/abs/1803.10406} {arXiv:1803.10406 {[}cond-mat.mes-hall{]}}
\BibitemShut{NoStop}%
\bibitem[{\citenamefont {Kachkachi}\ and\ \citenamefont   {Bonet}(2006)}]{Kachkachi_PhysRevB2006}\BibitemOpen
\bibfield {author} {\bibinfo {author} {\bibfnamefont{H.}~\bibnamefont{Kachkachi}}\ and\ \bibinfo
{author} {\bibfnamefont{E.}~\bibnamefont{Bonet}},\ }\bibfield
{title} {\enquote{\bibinfo {title} {{Surface-induced cubic
anisotropy in nanomagnets}},}\ }\href{http://\%5C\%5Cdoibase\%5C\%20\%5C\%20\%5C\%2010.1103/PhysRevB.73.224402}{\bibfield  {journal} {\bibinfo  {journal} {Phys.   Rev. B}\ }\textbf {\bibinfo {volume} {73}},\ \bibinfo {pages} {224402}   (\bibinfo {year} {2006})}\BibitemShut{NoStop}%
\bibitem[{\citenamefont {Garanin}\ and\ \citenamefont   {Kachkachi}(2009)}]{garkac09prb}\BibitemOpen
\bibfield {author} {\bibinfo {author} {\bibfnamefont{D.~A.}\ \bibnamefont{Garanin}}\ and\ \bibinfo
{author} {\bibfnamefont{H.}~\bibnamefont{Kachkachi}},\ }\bibfield
{title} {\enquote{\bibinfo {title} {Magnetization reversal
via internal spin waves in magnetic nanoparticles},}\ }\href@noop
{} {\bibfield {journal} {\bibinfo {journal} {{Phys. Rev.
B}}\ } {\bibinfo {volume} {80}},\ \bibinfo {pages}
{014420} (\bibinfo {year} {2009})}\BibitemShut{NoStop}%
\bibitem[{\citenamefont {Smit}\ and\ \citenamefont   {Beljers}(1955)}]{SmitBeljers1955}\BibitemOpen
\bibfield {author} {\bibinfo {author} {\bibfnamefont{J.}~\bibnamefont{Smit}}\ and\ \bibinfo
{author} {\bibfnamefont{H.~G.}\ \bibnamefont{Beljers}},\ }\bibfield
{title} {\enquote{\bibinfo {title} {Ferromagnetic resonance
absorption in {BaFe$_{12}$O$_{19}$}, a highly anisotropic crystal},}\ }\href@noop
{} {\bibfield {journal} {\bibinfo {journal} {Philips Res.
Rep.}\ }\textbf{\bibinfo {volume} {10}},\ \bibinfo {pages}
{113} (\bibinfo {year} {1955})}\BibitemShut{NoStop}%
\bibitem[{\citenamefont {Kachkachi}\ and\ \citenamefont   {Schmool}(2007)}]{kacsch07epjb}\BibitemOpen
\bibfield {author} {\bibinfo {author} {\bibfnamefont{H.}~\bibnamefont{Kachkachi}}\ and\ \bibinfo
{author} {\bibfnamefont{D.~S.}\ \bibnamefont{Schmool}},\ }\bibfield
{title} {\enquote{\bibinfo {title} {Ferromagnetic resonance in systems
with competing uniaxial and cubic anisotropies},}\ }\href@noop
{} {\bibfield {journal} {\bibinfo {journal} {Eur. Phys. J. B}\ }\textbf{\bibinfo {volume} {56}},\ \bibinfo {pages}
{27--33} (\bibinfo {year} {2007})}\BibitemShut{NoStop}%
\bibitem[{\citenamefont {Gurevich}\ and\ \citenamefont   {Melkov}(1996)}]{gurmel96crcpress}\BibitemOpen
\bibfield {author} {\bibinfo {author} {\bibfnamefont{A.~G.}~\bibnamefont{Gurevich}}\ and\ \bibinfo
{author} {\bibfnamefont{G.~A.}\ \bibnamefont{Melkov}},\ }\href@noop
{} {\bibinfo {title} {Magnetization Oscillations and Waves}}\ (\bibinfo {publisher} {CRC Press},\ \bibinfo {address} {Boca Raton, FL},\ \bibinfo {year} {1996})\BibitemShut{NoStop}%
\bibitem[{\citenamefont {Pigeau}\ \emph {et~al.}(2012)\citenamefont {Pigeau}   \emph {et~al.}}]{pigeauetal12prl}\BibitemOpen
\bibfield {author} {\bibinfo {author} {\bibfnamefont{B.}~\bibnamefont{Pigeau}}
\emph{et~al.},\ }\bibfield {title} {\enquote{\bibinfo {title}
{Measurement of the dynamical dipolar coupling in a pair of magnetic
nano-disks using a ferromagnetic resonance force microscope},}\ }\href@noop
{} {\bibfield {journal} {\bibinfo {journal} {{Phys. Rev.
Lett.}}\ } {\bibinfo {volume} {109}},\ \bibinfo {pages}
{247602} (\bibinfo {year} {2012})}\BibitemShut{NoStop}%
\bibitem[{\citenamefont {Naletov}\ \emph {et~al.}(2011)\citenamefont   {Naletov}, \citenamefont {de~Loubens}, \citenamefont {Albuquerque},   \citenamefont {Borlenghi}, \citenamefont {Cros}, \citenamefont {Faini},   \citenamefont {Grollier},\ and\ \citenamefont   {Hurdequint}}]{naletovetal10prb}\BibitemOpen
\bibfield {author} {\bibinfo {author} {\bibfnamefont{V.~V.}\ \bibnamefont{Naletov}},
\bibinfo {author} {\bibfnamefont{G.}~\bibnamefont{de~Loubens}},
\bibinfo {author} {\bibfnamefont{G.}~\bibnamefont{Albuquerque}},
\bibinfo {author} {\bibfnamefont{S.}~\bibnamefont{Borlenghi}},
\bibinfo {author} {\bibfnamefont{V.}~\bibnamefont{Cros}},
\bibinfo {author} {\bibfnamefont{G.}~\bibnamefont{Faini}},
\bibinfo {author} {\bibfnamefont{J.}~\bibnamefont{Grollier}},
\ and\ \bibinfo {author} {\bibfnamefont{H.}~\bibnamefont{Hurdequint}},\ }\bibfield
{title} {\enquote{\bibinfo {title} {Identification and selection
rules of the spin-wave eigenmodes in a normally magnetized nanopillar},}\ }\href@noop
{} {\bibfield {journal} {\bibinfo {journal} {{Phys. Rev.
B}}\ }\textbf{\bibinfo {volume} {84}},\
 \bibinfo {pages} {224423} (\bibinfo {year} {2011})}\BibitemShut{NoStop}%
\bibitem[{\citenamefont {{I. L{\'o}pez-V{\'a}zquez, {\`O}. Iglesias, and D.   Serantes}}(2026)}]{lopezvazquezetal26prb}\BibitemOpen
\bibfield {author} {\bibinfo {author} {\bibnamefont{{I.
L{ó}pez-V{á}zquez, {Ò}. Iglesias, and D. Serantes}}},\ }\bibfield
{title} {\enquote{\bibinfo {title} {Including nanoparticle shape
into macrospin models},}\ }\href@noop
{} {\bibfield {journal} {\bibinfo {journal} {Phys. Rev.
B}\ }\textbf{\bibinfo {volume} {114}},\ \bibinfo {pages}
{014421} (\bibinfo {year} {2026})}\BibitemShut{NoStop}%
\end{thebibliography}

\makeatletter \providecommand{\@ifxundefined}[1]{\@ifx{#1\undefined}
}\providecommand{\@ifnum}[1]{\ifnum #1\expandafter \@firstoftwo
\else \expandafter \@secondoftwo \fi }\providecommand{\@ifx}[1]{\ifx #1\expandafter \@firstoftwo \else \expandafter
\@secondoftwo \fi }\providecommand{\natexlab}[1]{#1}\providecommand{\enquote}[1]{``#1''}\providecommand{\bibnamefont}[1]{#1}\providecommand{\bibfnamefont}[1]{#1}\providecommand{\citenamefont}[1]{#1}\providecommand{\href@noop}[0]{\@secondoftwo}\providecommand{\href}[0]{\begingroup \@sanitize@url \@href}\providecommand{\@href}[1]{\@@startlink{#1}\@@href}\providecommand{\@@href}[1]{\endgroup#1\@@endlink}\providecommand{\@sanitize@url}[0]{\catcode `\\=12\catcode `\$=12\catcode `\&=12\catcode `\^^23=12\catcode `\^=12\catcode `\_=12\catcode `\%=12\relax}\providecommand{\@@startlink}[1]{}\providecommand{\@@endlink}[0]{}\providecommand{\url}[0]{\begingroup\@sanitize@url \@url }\providecommand{\@url}[1]{\endgroup\@href {#1}{\urlprefix }}\providecommand{\urlprefix}[0]{URL }\providecommand{\Eprint}[0]{\href }\providecommand{\doibase}[0]{http://dx.doi.org/}\providecommand{\selectlanguage}[0]{\@gobble}\providecommand{\bibinfo}[0]{\@secondoftwo}\providecommand{\bibfield}[0]{\@secondoftwo}\providecommand{\translation}[1]{[#1]}\providecommand{\BibitemOpen}[0]{}\providecommand{\bibitemStop}[0]{}\providecommand{\bibitemNoStop}[0]{.\EOS\space}\providecommand{\EOS}[0]{\spacefactor3000\relax}\providecommand{\BibitemShut}[1]{\csname bibitem#1\endcsname}\let\auto@bib@innerbib\@empty

\end{document}